\documentclass[acmsmall,screen]{acmart}

\AtBeginDocument{%
  }

\setcopyright{acmlicensed}
\copyrightyear{2018}
\acmYear{2018}
\acmDOI{XXXXXXX.XXXXXXX}

\acmJournal{JACM}
\acmVolume{37}
\acmNumber{4}
\acmArticle{111}
\acmMonth{8}

\usepackage{amsmath}
\usepackage{textcomp}
\usepackage{pifont}
\usepackage{bbding}
\usepackage{stmaryrd}
\usepackage[misc]{ifsym}
\usepackage{nicefrac}
\usepackage{xspace}
\usepackage{tikz}
\usepackage{wrapfig}
\usepackage[most]{tcolorbox}
\tcbuselibrary{breakable}
\usepackage{enumitem}
\usepackage{multirow}
\usepackage{multicol}
\usepackage{tabularx}
\usepackage{array}
\usepackage{colortbl}
\usepackage{makecell}
\usepackage{arydshln}
\usepackage{threeparttable}
\usepackage{nicematrix}
\usepackage{listings}
\usepackage[ruled,vlined,linesnumbered]{algorithm2e}
\usepackage{ragged2e}
\usepackage{rotating}
\usepackage{adjustbox}
\usepackage{needspace}
\usepackage{seqsplit}

\graphicspath{{figures/}}

\lstdefinestyle{mystyle}{
    language=Java,
    basicstyle=\ttfamily\footnotesize,
    keywordstyle=\bfseries\color{blue!60!black},
    commentstyle=\itshape\color{green!40!black},
    stringstyle=\color{purple!60!black},
    showstringspaces=false,
    breaklines=true,
    breakatwhitespace=true,
    tabsize=2,
    frame=none,
    aboveskip=0pt,
    belowskip=0pt
}

\SetAlCapNameFnt{\footnotesize}
\SetAlCapFnt{\footnotesize}

\newcommand{\PathConFuzz}{\textsc{PathConFuzz}\xspace}

\newcounter{AbelCommentCounter}
\newcommand{\addu}[1]{
    \stepcounter{AbelCommentCounter}
    \textcolor{orange}{\textit{/**Abel's comment [\arabic{AbelCommentCounter}]: I don't understand the intended meaning in the next sentence. Please revise/delete/explain. **/}}
}

\newcommand{\adns}[1]{
    \stepcounter{AbelCommentCounter}
    \textcolor{orange}{\textit{/**Abel's comment [\arabic{AbelCommentCounter}]: I'm not sure that I have captured the intended meaning in the next sentence. Please check/confirm. **/}}
}

\newcounter{ChenhuiCommentCounter}
\newcommand{\chddu}[1]{
    \stepcounter{ChenhuiCommentCounter}
    \textcolor{orange}{\textit{/**Chenhui's comment [\arabic{ChenhuiCommentCounter}]: I don't understand the intended meaning in the next sentence. Please revise/delete/explain. **/}}
}

\newcommand{\chdns}[1]{
    \stepcounter{ChenhuiCommentCounter}
    \textcolor{orange}{\textit{/**Chenhui's comment [\arabic{ChenhuiCommentCounter}]: I'm not sure that I have captured the intended meaning in the next sentence. Please check/confirm. **/}}
}

\newcounter{XJXCommentCounter}
\newcommand{\xddu}[1]{
    \stepcounter{XJXCommentCounter}
    \textcolor{blue}{\textit{/**XJX's comment [\arabic{XJXCommentCounter}]: I don't understand the intended meaning in the next sentence. Please revise/delete/explain. **/}}
}

\newcommand{\xdns}[1]{
    \stepcounter{XJXCommentCounter}
    \textcolor{blue}{\textit{/**XJX's comment [\arabic{XJXCommentCounter}]: I'm not sure that I have captured the intended meaning in the next sentence. Please check/confirm. **/}}
}

\begin{document}

\title{\PathConFuzz: Constraint-Guided Fuzzing via Path Analysis for Web Applications}

\author{Xiarun Chen}
\orcid{0009-0002-1789-4584}
\email{xiar\_c@pku.edu.cn}
\authornotemark[1]
\affiliation{
  \institution{School of Software and Microelectronics, Peking University}
  \city{Beijing}
  \postcode{100191}
  \country{China}
}

\author{Jiaxing Xu}
\orcid{0009-0002-1702-313X}
\email{jxxu25@stu.pku.edu.cn}
\authornote{Co-first authors who contributed equally to this work.}
\affiliation{
  \institution{School of Software and Microelectronics, Peking University}
  \city{Beijing}
  \postcode{100191}
  \country{China}
}

\author{Chenhui Cui}
\orcid{0009-0004-8746-316X}
\email{3230002105@student.must.edu.mo}
\affiliation{
  \institution{School of Computer Science and Engineering, Macau University of Science and Technology}
  \city{Macao SAR}
  \postcode{999078}
  \country{China}
}

\author{Chunrong Fang}
\orcid{0000-0002-9930-7111}
\email{fangchunrong@nju.edu.cn}
\affiliation{
  \institution{State Key Laboratory for Novel Software Technology, Nanjing University}
  \city{Nanjing}
  \state{Jiangsu}
  \postcode{210023}
  \country{China}
}

\author{Wenjun Wu}
\orcid{0000-0003-2998-8828}
\email{wwj09315@buaa.edu.cn}
\affiliation{
  \institution{School of Artificial Intelligence (Institute of Artificial Intelligence), Beihang University}
  \city{Beijing}
  \postcode{100191}
  \country{China}
}

\author{Weiping Wen}
\orcid{0009-0002-6313-2943}
\email{weipingwen@pku.edu.cn}
\authornotemark[2]
\affiliation{
  \institution{School of Software and Microelectronics, Peking University}
  \city{Beijing}
  \postcode{100191}
  \country{China}
}

\author{Tao Li}
\orcid{0009-0001-7413-9692}
\email{abelli@buaa.edu.cn}
\authornote{Corresponding author}
\affiliation{
  \institution{School of Artificial Intelligence (Institute of Artificial Intelligence), Beihang University}
  \city{Beijing}
  \postcode{100191}
  \country{China}
}

\author{Rubing Huang}
\orcid{0000-0002-1769-6126}
\email{rbhuang@must.edu.mo}
\affiliation{
  \institution{School of Computer Science and Engineering, Macau University of Science and Technology}
  \city{Macao SAR}
  \postcode{999078}
  \country{China}
}

\author{Tsong Yueh Chen}
\email{tychen@swin.edu.au}
\orcid{0000-0003-3578-0994}
\affiliation{
  \institution{Department of Computing Technologies, Swinburne University of Technology}
  \postcode{3122}
  \city{Melbourne}
  \state{Victoria}
  \country{Australia}
}

\renewcommand{\shortauthors}{Chen et al.}

\begin{abstract}
Automated vulnerability detection is essential to ensuring the security of web applications.
Although fuzzing has been widely adopted for vulnerability discovery, generating effective inputs remains challenging because web applications impose complex structural and semantic constraints.
Existing fuzzing techniques often produce invalid inputs that fail to reach security-sensitive operations.
Static analysis can complement fuzzing by identifying security-relevant paths from external inputs to sensitive operations; however, the resulting paths indicate only potential reachability rather than concrete triggering inputs or confirmed exploitability.
Recent advances in large language models (LLMs) offer new opportunities to understand program semantics and extract implicit constraints from source code.
However, applying LLMs directly to web fuzzing remains challenging because of complex execution paths and errors in semantic reasoning.
To address these challenges, we propose \PathConFuzz, a constraint-guided fuzzing framework that integrates static program analysis with LLM-based semantic reasoning.
Using a query-generation model, \PathConFuzz produces vulnerability-specific CodeQL queries and executes them to identify candidate paths.
A separate constraint-inference model recovers structured path-level constraints, which LLM-assisted mapping then translates into reusable fuzzing configurations.
A vulnerability finding requires a security-relevant effect to be confirmed through dynamic execution.
We construct a path-constraint dataset for Java web applications that contains 1802 annotated paths and evaluate \PathConFuzz on open-source projects.
The default constraint model, qwen-7b(FL), achieves a constraint-extraction F1 of 87.59\%, while \PathConFuzz with this model confirms 60.4 of the 72 reference vulnerabilities in the main benchmark and 20 of the 21 in the extended benchmark.
\PathConFuzz discovers 17 previously unknown vulnerabilities, 16 of which have been assigned CVE identifiers.
\end{abstract}



\received{17 November 2026}

\maketitle

\section{Introduction}
\label{SEC:Introduction}

As server-side web applications grow increasingly complex, ensuring their security has become a critical concern.
Exposed through MVC controller routes, form handlers, and RESTful APIs, server-side web applications and their underlying backend components routinely process user identities, business data, and other security-sensitive information; if exploited, vulnerabilities in these applications may lead to unauthorized access, sensitive data leakage, or further system compromise \cite{ref70}.
Automated vulnerability detection is therefore essential for identifying potential security flaws before they can be exploited~\cite{ref1,ref2}.
Fuzzing is widely used in both academia and industry to discover vulnerabilities by automatically generating test inputs and observing whether they trigger unexpected program behaviors~\cite{ref6,ref18,ref19,ref27}.
However, fuzzing web applications remains challenging because test inputs must conform to request-level structures while satisfying application-level semantic constraints.
Such requirements include structured formats such as JSON and XML, dependencies among multiple parameters, stateful multi-request prerequisites, and complex business rules~\cite{ref4,ref28}.

Existing web vulnerability-detection techniques struggle both to identify vulnerability-relevant paths and to exercise those paths with concrete requests.
Mutation-based fuzzers typically generate many invalid inputs that early-stage sanitizers or framework-level filters reject before the inputs reach security-sensitive operations~\cite{ref20,ref22}.
Static taint analysis can track untrusted data from sources to security-sensitive sinks and thereby identify potentially vulnerable paths, each of which captures a possible propagation of attacker-controlled input toward a security-sensitive operation.
Such paths narrow the program space for vulnerability analysis, but identifying them depends heavily on the underlying analysis rules and source--sink models~\cite{ref73,ref74}.
Moreover, statically reported paths indicate only potential data propagation and may remain infeasible because of complex validation logic, such as regular expressions, customized sanitizers, inter-parameter dependencies, or application-specific business constraints~\cite{ref3,ref4}.
Specifically, bridging the gap from a static candidate path to a confirmed vulnerability requires satisfying three distinct stages: \emph{path reachability} (satisfying branch guards and type checks along the path), \emph{vulnerability triggering} (surviving ordered sanitizers and breaking out of sink contexts), and \emph{verification success} (observing a concrete security effect across stateful request sequences).

Recent studies have begun to use constraint information and large language models (LLMs) to improve fuzzing effectiveness~\cite{ref31,ref34,ref36}.
HLPFuzz~\cite{ref71} leverages LLMs to solve complex constraints in language processors, while WDFuzz~\cite{ref70} extracts parameter structures and semantic constraints from Java web programs to facilitate request generation.
These studies demonstrate that constraint information can help fuzzers reach target program states.
Although LLMs can assist with vulnerability-specific static-query generation and recover implicit constraints that traditional symbolic execution or API schemas cannot fully capture, directly applying general-purpose LLMs to these tasks remains unreliable.
Generated CodeQL queries may contain syntactic errors, use mismatched APIs, or specify incomplete data flows, resulting in compilation failures or inaccurate analysis results, while hallucinations may cause LLMs to infer incorrect constraints or emit brittle one-off test requests~\cite{ref15,ref16,ref39}.
Consequently, a core question remains: \emph{how can we transform candidate static propagation paths into a structured, reusable constraint representation that continuously guides request generation, mutation, stateful execution, and runtime verification?}

To address these challenges, we propose \PathConFuzz, a constraint-guided fuzzing framework for Java web applications.
Given a target application's source code, \PathConFuzz internally enumerates the supported vulnerability types and uses a fine-tuned query-generation model to produce the corresponding CodeQL queries.
CodeQL executes these queries to identify candidate source-to-sink paths, after which \PathConFuzz constructs a compact slice for each path and uses a fine-tuned constraint-inference model to recover structured path-level semantic constraints.
LLM-assisted mapping translates these constraints into reusable rules for input generation, mutation, cross-request state binding, and HTTP request construction, and dynamic execution verifies whether the resulting requests produce a security-relevant effect.
Central to the design is retaining inferred path conditions as structured rules that continue to guide request generation and mutation rather than limiting the model output to individual request examples.

In this work, we instantiate \PathConFuzz for Java web applications.
We select Java because of its widespread adoption and mature web-development ecosystem, which together provide a representative setting for evaluating path-level constraint analysis techniques.
To support model training and constraint analysis, we construct a path-constraint dataset for Java web applications~\cite{ref38}.
The dataset contains 302 vulnerable paths and 1500 non-vulnerable paths with detailed constraint annotations.
We systematically evaluate \PathConFuzz on open-source web projects and compare its performance with that of existing fuzzing and vulnerability-detection approaches.
On the five main projects, the default configuration confirms more vulnerabilities and completes testing faster than the evaluated independent methods.
It confirms 60.4 of the 72 reference vulnerabilities and discovers 17 previously unknown vulnerabilities in real-world open-source projects, 16 of which have been assigned CVE identifiers.

In summary, this paper makes the following contributions:

\begin{itemize}[leftmargin=2em, topsep=0pt, itemsep=0pt, parsep=0pt, partopsep=0pt]

    \item
    We develop a path-level semantic constraint representation for Java web vulnerability detection to systematically characterize the semantic conditions governing the execution of potentially vulnerable paths.
    Based on this representation, we construct a path-constraint dataset containing 1802 manually verified program paths, including 302 vulnerable paths and 1500 non-vulnerable paths.

    \item
    We propose \PathConFuzz, which uses task-specific models to generate vulnerability-specific CodeQL queries and infer structured semantic constraints from the resulting candidate paths.
    LLM-assisted constraint mapping converts the inferred constraints into reusable rules for input generation, mutation, stateful request construction, and runtime observation.

    \item
    We implement \PathConFuzz and conduct an extensive evaluation on real-world Java web projects.
    The evaluation measures detection effectiveness and resource consumption.
    \PathConFuzz confirms 60.4 of the 72 reference vulnerabilities and identifies 17 previously unknown vulnerabilities, 16 of which have been assigned CVE identifiers.

\end{itemize}

The implementation and all available data used in this study are publicly available at \url{https://figshare.com/s/a6592ba2d9a003e1d0b7}.

The remainder of this paper is structured as follows.
Section~\ref{SEC:Preliminaries} introduces the preliminaries of web application testing, program paths, taint analysis, and semantic constraints.
Section~\ref{SEC:MotivationProblem} presents the motivation and problem statement.
Section~\ref{SEC:Approach} details the proposed \PathConFuzz framework.
Section~\ref{SEC:StudyDesign} describes the experimental design.
Section~\ref{SEC:ResultsDiscussions} presents the experimental results and discussion.
Section~\ref{SEC:RelatedWork} discusses related work.
Finally, Section~\ref{SEC:ConclusionsFutureWork} concludes the paper.

\section{Preliminaries}
\label{SEC:Preliminaries}

This section introduces the concepts underlying path-level constraint analysis and web application testing.

\subsection{Web Application Testing}

Server-side web applications process HTTP requests across page controllers, form handlers, and RESTful API endpoints according to routing rules, input data, application state, and backend business logic.
Each request comprises a method, a URL path, query parameters, headers, cookies, and a body that may use JSON, XML, form data, or multipart encoding.

Fuzzing repeatedly generates or mutates inputs and observes the resulting executions~\cite{ref18,ref19}.
Web fuzzing constructs requests, varies individual request components, and observes the resulting responses and server-side behavior~\cite{ref28,ref66}.
Endpoints may require specific methods, parameter locations, and body structures; violating these requirements can prevent a request from reaching application logic~\cite{ref28,ref66,ref70}.

Stateful testing must also preserve authentication, session information, and dependencies on resources or values established by earlier requests~\cite{ref62,ref63,ref67}.
Existing approaches construct requests and interaction sequences from API specifications, execution feedback, request traces, or runtime state~\cite{ref62,ref63,ref64,ref67}.

\subsection{Program Paths and Taint Analysis}

A program path represents a sequence of statements, basic blocks, or control-flow nodes traversed during one possible execution.
Within a function, possible execution paths are commonly represented by a control-flow graph in which nodes denote program statements or basic blocks and edges denote possible control transfers.
In a web application, an execution path may span multiple functions, classes, and modules because request data often propagates through controllers, service methods, utility functions, and data-access components.

Let $p$ denote a program path. A concrete execution can traverse $p$ only when the program input and runtime state satisfy the conditions required by its selected branches. 
These conditions specify whether each check must succeed or fail along the path.
For web applications, they may involve request parameters, HTTP metadata, session variables, string-processing operations, and dependencies among multiple input values.

Taint analysis is a program-analysis technique for tracking how externally controlled data propagates through a program~\cite{ref3,ref4}.
A typical taint-analysis model contains three basic elements.
A \textit{source} denotes a program location where untrusted data enters the application, such as a URL parameter, request-body field, HTTP header, or cookie.
A \textit{sink} denotes a security-sensitive operation that consumes the propagated data, such as a database query, command-execution function, file-system operation, or response-generation operation.
A \textit{sanitizer} denotes an operation intended to validate, normalize, encode, filter, or otherwise transform untrusted input before it reaches a sensitive operation.

A taint-propagation path captures how data flows from a source to a sink through assignments, method calls, return values, object fields, and data transformations.
Unlike a complete execution path, it need not enumerate every statement executed between the source and sink.
Interprocedural taint analysis also considers propagation across function boundaries and along call chains.
Such paths compactly represent security-relevant program behaviors and are widely used in vulnerability detection and web-application security analysis~\cite{ref4,ref68,ref69}.

Static taint analysis generally overapproximates possible program behaviors to reduce the risk of missing relevant data flows.
Consequently, a reported source-to-sink path indicates only that the data flow is possible under the static program model.
Whether a concrete request can exercise the path also depends on the branch conditions, validation logic, data transformations, and runtime states encountered during execution~\cite{ref4,ref68,ref69}.

\subsection{Semantic Constraints}

Semantic constraints are conditions on input values and runtime state that govern whether and how a program operation executes.
They arise from type conversions, comparisons, regular expressions, string operations, validation functions, framework annotations, and state checks. 
Syntactic validity alone does not satisfy these conditions: a valid JSON object may still contain an out-of-range value or inconsistent parameters.

Along a target path, these conditions determine the required branch outcomes, transformations, and state dependencies.
They can involve input types, ranges, lengths, encodings, parameter relations, request methods and locations, authentication, sessions, and resources established by previous operations~\cite{ref4,ref62,ref63,ref66,ref67,ref70}.

Satisfying a target path's conditions does not necessarily entail passing validation.
An exception-handling path may instead require a conversion or check to fail.
Semantic-constraint analysis must therefore preserve the outcome required by the selected path rather than treat every input check as a condition that must succeed.

\section{Motivation and Problem Statement}
\label{SEC:MotivationProblem}

This section motivates constraint-guided testing and formulates the problem addressed by \PathConFuzz.

\subsection{Motivating Example}

\begin{figure*}[t]
    \centering
    \includegraphics[width=0.98\textwidth]{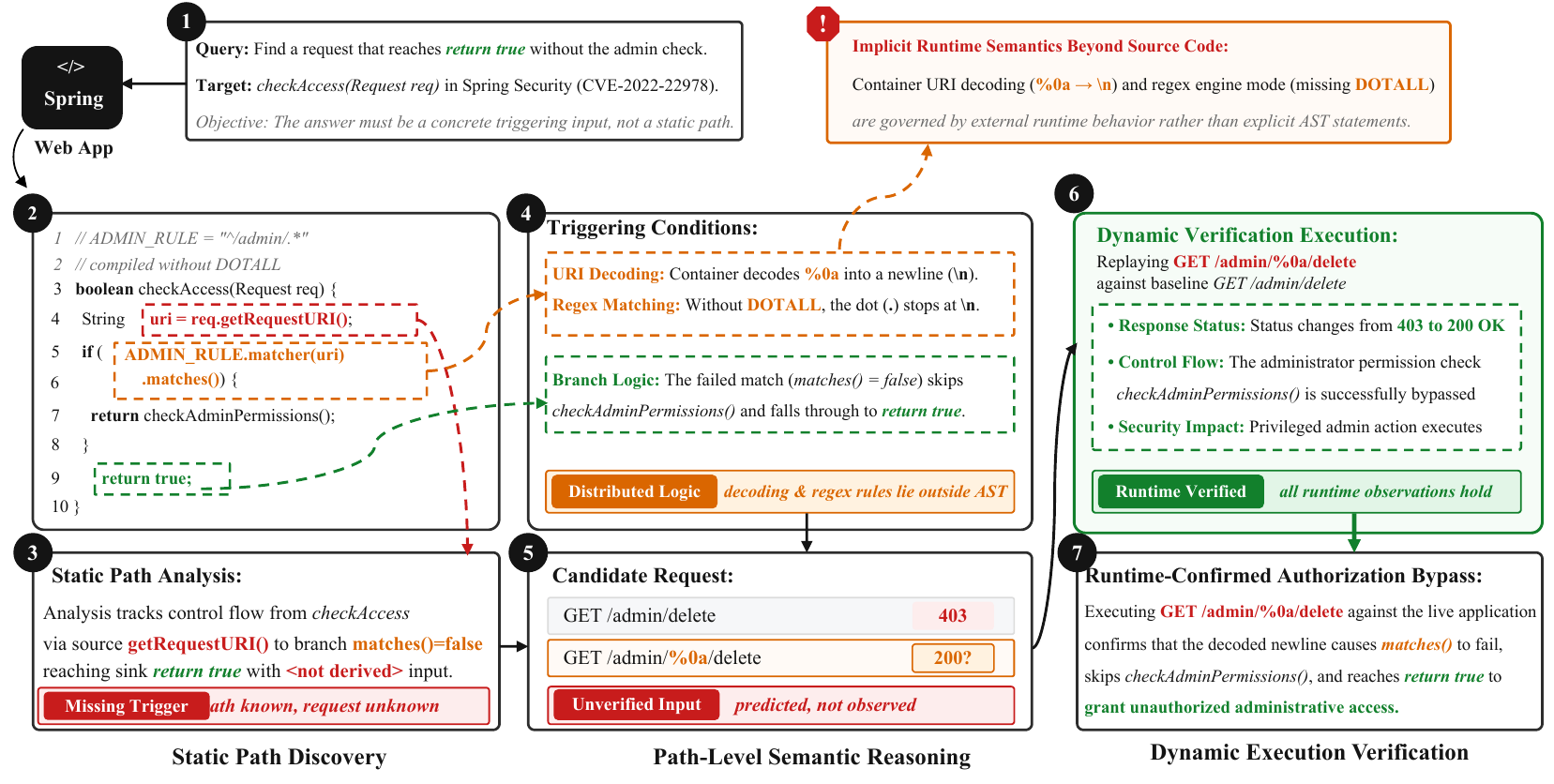}
    \caption{
    Motivating example based on CVE-2022-22978.
    Static analysis identifies the security-relevant authorization path,
    while constructing a triggering request requires combining request-processing behavior, regular-expression semantics, and application control logic.
    A vulnerability finding is reported only when executing the resulting request confirms the expected bypass.
    }
    \label{fig:motivating-example}
\end{figure*}

A security-relevant static path does not by itself constitute an executable vulnerability test.
To illustrate the gap between static-path discovery and vulnerability confirmation, we use a simplified authorization example based on \textit{CVE-2022-22978}, which involves the regular-expression semantics of Spring Security's \texttt{RegexRequestMatcher}.
Figure~\ref{fig:motivating-example} shows the relevant control flow, the conditions for constructing a triggering request, and the runtime observations required to confirm a bypass.
The example assumes that request processing exposes a line terminator to the matcher and that the authorization configuration permits requests that do not match the protected pattern.

During the static path-discovery stage in Fig.~\ref{fig:motivating-example}, \texttt{ADMIN\_RULE.matcher(uri).matches()} checks request-controlled input.
A successful match invokes \texttt{checkAdminPermissions()}, whereas a failed match reaches \texttt{return true} and skips the permission check.
Static analysis can identify the request-controlled source, the security-relevant branch, and the authorization logic.
However, these program relations alone do not reveal which concrete request can force an administrative path to take the bypass branch.

Deriving a triggering request requires a joint interpretation of request processing, regular-expression semantics, and authorization logic, as illustrated in the path-level semantic reasoning stage of Fig.~\ref{fig:motivating-example}.
Under the assumptions above, the matcher receives a path string containing the line terminator encoded as \texttt{\%0a} in \texttt{/admin/\%0a/delete}.
The regular expression \texttt{\textasciicircum/admin/.*} is evaluated without \texttt{DOTALL}, so the dot character does not match the line terminator and the match fails.
The simplified authorization flow then follows the unmatched branch and skips \texttt{checkAdminPermissions()}.
The candidate request therefore depends on both the matcher input and the behavior of the unmatched authorization branch, not on the regular expression alone.

The inferred request nevertheless remains a testing hypothesis.
As shown in the dynamic-execution verification stage of Fig.~\ref{fig:motivating-example}, this hypothesis must be instantiated as a concrete HTTP request and executed against the target application.
The runtime execution must confirm that the matching result actually changes, the permission check is skipped, and unauthorized access is observed.
Thus, static path discovery identifies \emph{where} security-relevant behavior occurs, semantic reasoning determines \emph{how} the behavior may be triggered, and dynamic execution determines whether the inferred trigger actually constitutes a vulnerability.

\noindent\textbf{Limitation 1: Static Paths Are Not Directly Actionable for Fuzzing.} The candidate path exposes request propagation and the authorization branch, but does not itself specify an input that takes the bypass branch.

\noindent\textbf{Limitation 2: Triggering Conditions Are Distributed Across Path Semantics.} The trigger depends jointly on request processing, regular-expression behavior, and the unmatched authorization branch, rather than on any one operation in isolation.

\noindent\textbf{Limitation 3: Inferred Constraints Are Not Vulnerability Evidence.} The inferred trigger remains a hypothesis until execution demonstrates the resulting unauthorized access.

\subsection{Key Challenges}

These limitations give rise to three challenges when transforming security-relevant program paths into verified vulnerability findings.

\noindent\textbf{Challenge 1: Security-Relevant Path Context Construction.} A complete Java web application contains substantially more code than is relevant to any individual vulnerability hypothesis.
The first challenge is to identify candidate source-to-sink paths and construct compact representations that preserve the source, sink, taint propagation, relevant function calls, branch predicates, validation operations, and data transformations required for semantic reasoning while excluding unrelated program context.

\noindent\textbf{Challenge 2: Path-Level Semantic Constraint Inference.} The second challenge is to recover distributed conditions while preserving the variable constrained by each condition, the branch outcome required by the target path, and the order of validation and transformation operations.
A check before substitution and the same check after substitution can impose different requirements on the original input.
The recovered representation must retain these relationships so that subsequent test generation does not treat the conditions as independent input hints.

\noindent\textbf{Challenge 3: Executable Constraint-Guided Verification.} The third challenge is to translate inferred semantic constraints into concrete fuzzing operations.
Different constraints must control value generation, mutation, request methods, parameter locations, and runtime observation.
The resulting requests must then be executed against the target application so that vulnerability findings are supported by concrete runtime behavior rather than static or model-level predictions.

Section~\ref{SEC:Approach} explains how \PathConFuzz addresses these challenges through path extraction, structured constraint inference, and execution-based verification.

\subsection{Problem Statement}

Given a Java web application $P$, static taint analysis identifies a set $\mathcal{P}$ of candidate source-to-sink paths.
For each candidate path $p\in\mathcal{P}$, a compact representation $X_p$ is constructed from program information relevant to the path's propagation and execution conditions.
The objective is to recover a structured semantic constraint set $C_p$ from $X_p$, where $C_p$ characterizes the conditions under which a concrete request or request sequence can exercise the corresponding path and activate the target sink.

The inferred constraints are translated into an executable, reusable fuzzing configuration $\mathrm{Conf}_p$ that guides request generation, mutation, and stateful execution against the target application.
This formulation explicitly distinguishes \emph{path reachability} (traversing the branch guards of $p$), \emph{vulnerability triggering} (satisfying the sanitization-survival and context-closure rules at the sink), and \emph{verification success}: a candidate path contributes to the set of verified vulnerability findings $V$ only when its runtime observations satisfy the corresponding vulnerability verification condition in $O_p$.

\section{Approach}
\label{SEC:Approach}

This section describes the design of \PathConFuzz and how path analysis, constraint inference, and dynamic testing interact within the framework.

\subsection{Overview}

\begin{figure}[t]
    \centering
    \includegraphics[width=\linewidth]{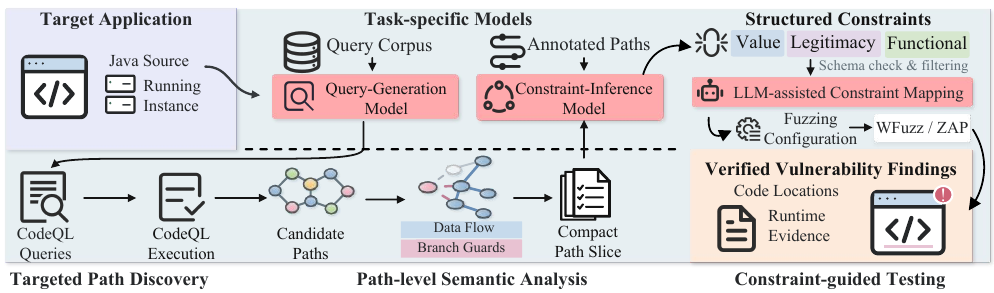}
    \caption{Overview of \PathConFuzz. Two task-specific models support targeted path discovery and path-level semantic analysis; constraint-guided testing produces findings supported by code locations and runtime evidence.}
    \label{fig:overview}
\end{figure}

\PathConFuzz takes as input the Java source code and a running instance of the target application and produces verified vulnerability findings that link code locations to runtime evidence.
As shown in Fig.~\ref{fig:overview}, its analysis-time workflow comprises \emph{Targeted Path Discovery}, \emph{Path-level Semantic Analysis}, and \emph{Constraint-guided Testing}.
The query corpus and annotated paths are used offline to prepare separate query-generation and constraint-inference checkpoints; the corresponding analysis components subsequently invoke these checkpoints.

\noindent\textbf{Targeted Path Discovery.} The system internally enumerates its supported vulnerability types and provides the query-generation model with each analysis objective and the relevant source context.
CodeQL executes the generated queries against the target's program database to identify candidate source-to-sink paths.

\noindent\textbf{Path-level Semantic Analysis.} Relevant data-flow information and branch guards are combined with each candidate path to construct a compact path slice.
The constraint-inference model analyzes this slice and produces a path assessment together with structured value, legitimacy, and functional constraints.
Schema checking and semantic filtering determine which path--constraint records are retained for testing.

\noindent\textbf{Constraint-guided Testing.} LLM-assisted constraint mapping translates the retained conditions into reusable fuzzing configurations.
These configurations guide input generation and ordered request execution with WFuzz or ZAP against the running target.
Runtime verification associates confirmed security effects with the relevant code locations, and equivalent findings are deduplicated.

Algorithm~\ref{alg:pathconfuzz} details path discovery and semantic analysis, while Algorithm~\ref{alg:constraint_mapping} covers constraint mapping and dynamic verification.

\subsection{Task-specific Models}

Query generation and path-constraint inference use separate task-specific checkpoints.

The query-generation model learns to produce CodeQL queries from an analysis objective and relevant program context, whereas the constraint-inference model learns to derive a candidate-path assessment and structured semantic constraints from a path slice.
The supervision for these models is described below, while the dataset composition and experimental model configurations are reported in Section~\ref{sec:pf-datasets}.

\subsubsection{Query-Generation Model}

\noindent\textbf{Query supervision.} The query-supervision data are drawn from Java queries and test queries in GitHub's official CodeQL repository~\cite{ref75}, controlled Java program--query pairs, and project-specific queries based on CWE-Bench-Java~\cite{ref12}.
Official-query records derive their analysis objectives from query names, descriptions, and CWE metadata. Program-level records pair pre-fix Java source, a requested vulnerability type, and the CodeQL version with a complete reference query.
For real projects, repository revisions, affected code locations, vulnerability descriptions, and fixes establish each pairing, while the corresponding reference queries are constructed and validated for this study.

\noindent\textbf{Supervision forms.} The prepared corpus also includes structure-conditioned generation and semantic-repair records. The former supplies a reference-derived structural plan, while the latter pairs an incorrect query and validation feedback with the corresponding reference query.
These supervision forms are distinct from the Source and CWE evaluation setting, in which the model receives the pre-fix source and requested vulnerability type but not the target's reference query, reference-derived plan, or fixed source.
Compilation checks and applicable pre-fix/post-fix behavioral checks assess reference-query quality; compilation alone does not establish that a query implements the intended analysis.

\subsubsection{Constraint-Inference Model}

\noindent\textbf{Annotated paths.} We construct an annotated path-constraint dataset for constraint inference. The dataset contains 302 vulnerability-containing paths from Java applications associated with CVE records, covering Cross-Site Request Forgery (CSRF), Denial of Service (DoS), deserialization vulnerabilities, Cross-Site Scripting (XSS), SQL Injection, Remote Code Execution (RCE), command execution, and path traversal.
We also collect 1500 non-vulnerable paths from widely used Java applications to expose the model to diverse path structures and constraint patterns, yielding 1802 annotated path samples in total.

The path-constraint dataset is constructed in three steps:
\begin{itemize}
    \item \textbf{Taint Propagation Path Analysis:} We use CodeQL to perform static taint analysis and recover source-to-sink propagation paths from the collected programs.
    When automated analysis does not provide the propagation information required to construct a training sample, we complete the corresponding path manually.
    Manual path recovery is restricted to dataset construction and is not required when \PathConFuzz analyzes target applications.
    \item \textbf{Path Constraint Annotation:} For each collected path, we inspect the statements relevant to its execution conditions and manually annotate the corresponding value, legitimacy, and functional constraints.
    \item \textbf{Training Sample Composition:} Each training sample combines the path-level program representation with its structured constraint annotation. Non-vulnerable samples are assigned ``None'' in the \textit{vulnerability\_type} field.
\end{itemize}

\begin{figure}[t]
    \centering
    \includegraphics[width=0.85\columnwidth]{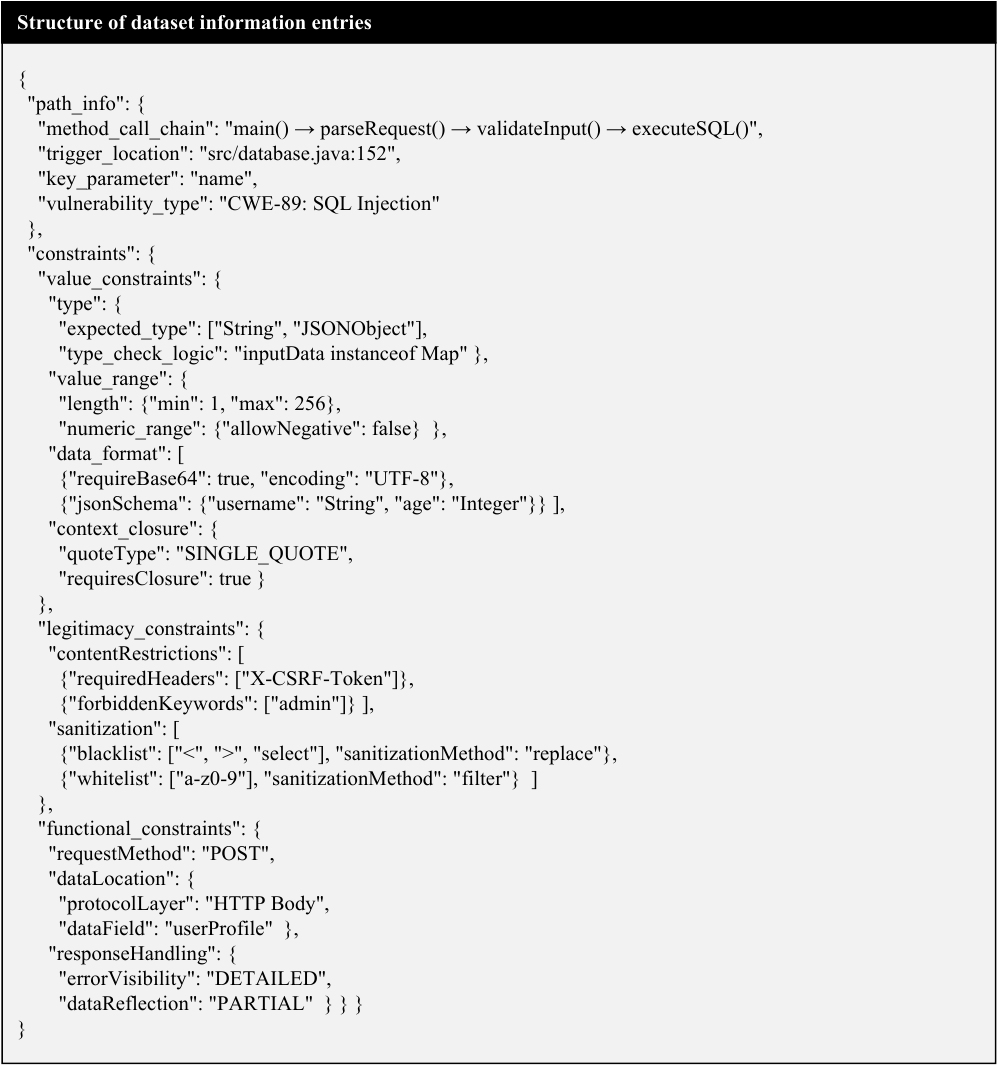}
    \caption{Structure of a path-level training sample.}
    \label{fig:structure}
\end{figure}

\noindent\textbf{Training pairs.} The input $X_{\mathrm{path}}$ is a linearized representation of the static taint slice. It contains method signatures, source and sink information, control-flow nodes involved in taint propagation, data-flow relations, and program statements relevant to constraint extraction. The output $Y_{\mathrm{constraints}}$ is a structured JSON object containing the vulnerability label and the manually verified value, legitimacy, and functional constraints.
Each condition links a variable and rule to supporting program evidence while preserving branch polarity and transformation order.
The vulnerability label and reference constraints belong to the supervised output, not to the program representation supplied as input.
The annotated record illustrated in Figure~\ref{fig:structure} therefore contains information from both sides of the training pair and does not constitute an undivided model input.

\noindent\textbf{Non-vulnerable samples.} Non-vulnerable paths constitute a larger portion of the dataset and also contain semantic constraints. Including both vulnerable and non-vulnerable paths exposes the model to input checks, transformations, and request conditions that do not necessarily lead to a vulnerability. A ``None'' vulnerability label therefore does not mean that the path has no constraints.

\noindent\textbf{Training and inference.} The training prompt provides the path-analysis task and an example of the required output format. The supplied path slice provides the program information to be analyzed, while its annotated output provides the supervised target. Supervision therefore covers both path assessment and the conditions needed for subsequent testing, rather than a vulnerability label alone. At inference time, the model receives the path representation without that reference output and must recover the corresponding assessment and constraints.

\noindent\textbf{Training progression.} Constraint-inference training progresses from samples dominated by individual conditions to samples containing interacting conditions across statements and functions.
This progression targets the distinction between recognizing a local check and recovering how multiple checks and transformations jointly constrain path execution.

\subsection{Targeted Path Discovery}

\noindent\textbf{Internal type enumeration.} The system internally iterates over its supported vulnerability types.
For each type, the query-generation model receives the corresponding analysis objective and relevant Java source context and produces a CodeQL query specifying sources, sinks, and propagation relations. The type conditions a query-generation call rather than requiring the user to label the target application.

\noindent\textbf{Query execution.} CodeQL compiles and executes the generated queries against the target's program database. A path query reports source--sink results together with propagation explanations and available source locations~\cite{ref75}.
The returned explanations form the candidate-path set $\mathcal{P}$, where each $p\in\mathcal{P}$ represents a possible propagation of externally controlled data toward a security-sensitive operation.
The Java source supports this static analysis; the running instance is used later for dynamic testing.

\subsection{Path-level Semantic Analysis}

\subsubsection{Path Slice Construction}

\noindent\textbf{Data-flow context.} Slice construction starts from the nodes and call sites represented by a candidate path $p$. Data-flow nodes corresponding to expressions or parameters are resolved using \texttt{asExpr()} or \texttt{asParameter()}, and their source locations identify the program elements to retain~\cite{ref75}. These elements initialize a worklist. Expansion adds the definitions supplying the retained values and the relevant assignments, validation operations, and transformations. At call boundaries, argument-to-parameter and return-value bindings preserve the relationships between caller and callee.

\noindent\textbf{Branch guards.} Control conditions are collected separately from data propagation. For each retained expression or statement, the analysis identifies its basic block and obtains Boolean guards through \texttt{g.controls(bb, branch)}~\cite{ref75}. Each annotation records the guard, the required true or false outcome, and the controlled block. The guard and the definitions supplying its operands are added to the worklist. Guard conditions remain associated with their controlled elements, so predicates from alternative branches are not combined into one unconditional requirement.
For exception-handling statements encountered in the candidate context, the analysis retains the associated control-flow and transformation information.

\noindent\textbf{Slice assembly.} Dependency expansion is restricted to the relevant call contexts and terminates when the worklist is empty.
Program elements are identified by location and call context to prevent repeated expansion while retaining their dependency links.
The resulting $X_p$ contains method signatures, source-located statements, data-flow links, call bindings, and guard annotations. Lexical order and dependency links preserve the scope and ordering of checks and transformations; the slice remains a representation of relevant program context rather than an asserted runtime trace. It uses the same input representation as $X_{\mathrm{path}}$ during training, without reference labels or constraints.

\subsubsection{Path-Constraint Representation}

Security-relevant web paths contain heterogeneous execution conditions arising from input checks, branch predicates, validation functions, string operations, framework annotations, and request-processing logic.
Unlike symbolic execution constraints (which encode low-level algebraic predicates for SMT solving), API contracts (which specify surface request syntax without internal program logic), or black-box stateful API graphs (which lack sink-level triggering conditions), to make these conditions learnable by the LLM and reusable in constraint-guided testing, \PathConFuzz organizes the constraint set $C_p$ for a path $p$ into value constraints $C_p^{\mathrm{val}}$, legitimacy constraints $C_p^{\mathrm{leg}}$, and functional constraints $C_p^{\mathrm{fun}}$.

An individual constraint is represented as $c=(v,t,r,e)$, where $v$ denotes the affected variable or request element, $t$ denotes the constraint subtype, $r$ records the rule or condition required by the target path, and $e$ records the supporting program evidence.
For a branch condition, $r$ specifies the outcome (branch polarity) required by the selected path, which can be either acceptance or rejection (e.g., deliberately triggering a validation-failure or exception branch).
Conditions on transformed values are interpreted at their corresponding operations rather than as interchangeable checks on the original input, preserving the exact order of sanitization and decoding operations along the path.
The evidence $e$ links each rule to the statements supporting this interpretation.
These elements are serialized into a structured JSON representation shared by manual annotation, model inference, and downstream fuzzing.

\noindent\textbf{Value Constraints.} Value constraints describe the input properties and type-check outcomes required to exercise the target path, including paths entered through failed validation. They include four types. \emph{Data Type} specifies the data type or type-check outcome relevant to the target path, such as interpreting an input as a string, integer, Boolean value, JSON object, or XML document. \emph{Value Range/Length} specifies numeric intervals and minimum or maximum length requirements imposed on strings, arrays, or other input values. \emph{Data Format} specifies required encodings, regular-expression patterns, file extensions, or structured formats, such as Base64, UUID, and application-specific JSON layouts. \emph{Context Closure Conditions} describe delimiters and surrounding syntactic contexts that affect how an input is interpreted when embedded into SQL statements, HTML documents, scripts, or templates.

\noindent\textbf{Legitimacy Constraints.} Legitimacy constraints describe the validation and transformation logic applied before an input reaches a security-sensitive operation. They include three types. \emph{Content-Specific Requirements} specify mandatory parameters, headers, tokens, prefixes, suffixes, fixed values, or other request elements required by the application. \emph{Keyword Filtering} describes validation rules that reject or restrict specific keywords, operators, whitespace characters, or special symbols. \emph{Deletion or Substitution} describes operations that remove, replace, escape, normalize, or encode selected portions of the input.

\noindent\textbf{Functional Constraints.} Functional constraints describe how requests are constructed and how their execution is observed, including prerequisite state and request ordering when a test spans multiple operations. The three request-level types are \emph{Request Method}, \emph{Data Location}, and \emph{Response Handling}. \emph{Request Method} specifies the HTTP method accepted by the target endpoint, such as GET, POST, PUT, or DELETE. \emph{Data Location} specifies the request component from which a value is obtained, including URL paths, query parameters, request bodies, headers, and cookies. \emph{Response Handling} describes observable behavior associated with path execution, such as response content, status codes, redirects, exceptions, or timing differences. Prerequisite operations and request ordering are incorporated when finalizing the request configuration in Algorithm~\ref{alg:constraint_mapping}.

\subsubsection{Structured Constraint Inference}

\noindent\textbf{Structured output.} The constraint-inference model $M$ takes the path slice $X_p$ as input and produces a structured output $Y_p$ containing the predicted vulnerability label and constraints.
\PathConFuzz verifies that the model output conforms to the predefined JSON schema before reading the constraint set $C_p$ and deriving the binary path assessment $a_p$ from the predicted label.
The parser assigns $a_p=0$ when \textit{vulnerability\_type} is ``None'' and $a_p=1$ when it identifies a vulnerability type.
The constraint set $C_p$ contains the predicted value, legitimacy, and functional constraints.
Nonconforming outputs are not translated into fuzzing configurations.

\noindent\textbf{Semantic filtering.} Paths with $a_p=1$ proceed to constraint mapping and dynamic testing, while paths with $a_p=0$ do not. Each retained record links the path, its slice, and its inferred constraints.
This linkage preserves code-location information for the final finding while supplying structured conditions to the testing component.
Algorithm~\ref{alg:pathconfuzz} summarizes path discovery, slice construction, and constraint inference.

\begin{algorithm}[t]
\small
\caption{Targeted Path Discovery and Path-level Semantic Analysis}
\label{alg:pathconfuzz}
\SetKwInput{KwIn}{Input}
\SetKwInput{KwOut}{Output}
\SetKwComment{Tcp}{$\triangleright$~}{}
\KwIn{Target source $P$, supported vulnerability types $\mathcal{V}_{\mathrm{type}}$, query-generation model $Q$, constraint-inference model $M$}
\KwOut{Retained path--constraint records $\mathcal{T}$}
$\mathcal{T}\leftarrow\emptyset$; $\mathit{DB}_P \leftarrow \mathrm{BuildCodeQLDB}(P)$\Tcp*[r]{construct program database for $P$}
\ForEach{$\tau \in \mathcal{V}_{\mathrm{type}}$}{
    $q \leftarrow Q(\tau, \mathrm{Context}(P, \tau))$\Tcp*[r]{generate vulnerability-specific query}
    \If{$\mathrm{Compile}(q, \mathit{DB}_P)$ succeeds}{
        $\mathcal{P}_\tau \leftarrow \mathrm{ExecQuery}(q, \mathit{DB}_P)$\Tcp*[r]{extract candidate source-to-sink paths}
        \ForEach{$p \in \mathcal{P}_\tau$}{
            $S \leftarrow \mathrm{InitNodes}(p)$; $W \leftarrow S$; $H \leftarrow \emptyset$\Tcp*[r]{seed slice with path nodes and calls}
            \While{$W\neq\emptyset$}{
                Pop $s \in W$; $W \leftarrow W \setminus \{s\}$\;
                $\Delta \leftarrow \mathrm{BackwardDefs}(s) \cup \mathrm{CallBindings}(s)$\Tcp*[r]{definitions and argument/return bindings}
                \ForEach{$(g, b) \in \mathrm{Guards}(\mathrm{BB}(s))$}{
                    $H \leftarrow H \cup \{(g, b, s)\}$; $\Delta \leftarrow \Delta \cup \{g\} \cup \mathrm{Defs}(g)$\Tcp*[r]{record branch polarity $b \in \{\mathrm{true}, \mathrm{false}\}$}
                }
                $\Delta \leftarrow \mathrm{FilterCallContext}(\Delta, p)$\Tcp*[r]{restrict to path-relevant call contexts}
                $W\leftarrow W\cup(\Delta\setminus S)$; $S\leftarrow S\cup\Delta$\;
            }
            $X_p \leftarrow \mathrm{Serialize}(S, H, \mathrm{Deps}(S))$\Tcp*[r]{assemble linearized path slice}
            $Y_p\leftarrow M(X_p)$\;
            \If{$\mathrm{ValidSchema}(Y_p)$}{
                $(\hat{y}_p, C_p) \leftarrow \mathrm{Parse}(Y_p)$; $a_p \leftarrow \mathbb{I}(\hat{y}_p \neq \text{``None''})$\Tcp*[r]{derive binary path assessment}
                \If{$a_p=1$}{
                    $\mathcal{T}\leftarrow\mathcal{T}\cup\{(p,X_p,C_p)\}$\;
                }
            }
        }
    }
}
\Return{$\mathcal{T}$}\;
\end{algorithm}

\subsection{Constraint-guided Testing}

For each retained path, this component translates its constraints into a reusable configuration, executes concrete tests against the running application, and collects runtime evidence. WFuzz and ZAP are alternative execution backends.
The mapping component determines how the conditions guide testing, while programmatic adapters perform configuration checks, bind requests, and execute them.

\subsubsection{LLM-assisted Constraint Mapping}

\noindent\textbf{Mapping model and input.} The mapping component uses gpt-5.6-terra~\cite{ref84} with a fixed mapping instruction and configuration schema. It is invoked as a general-purpose mapping backend rather than trained as a third task-specific checkpoint. The input contains the retained constraint records, their associated evidence, the available request templates and entry-point metadata, and the supported configuration operations.
The mapper receives the conditions selected for testing rather than the complete source or path slice, thereby leaving constraint recovery to the preceding component.

\noindent\textbf{Reusable configuration.} The output is $\mathrm{Conf}_p=(D_p,G_p,S_p,R_p,O_p)$, where $D_p$ is the token dictionary, $G_p$ contains input-generation and mutation rules, $S_p$ contains relations among generated values, $R_p$ specifies request templates and ordering, and $O_p$ specifies the runtime verification oracle. Each request step records its input bindings and response-derived outputs.
Rather than producing a single concrete request, the mapping produces rules and bindings that can be instantiated repeatedly.

\noindent\textbf{Value-Constraint Mapping.} Value constraints determine the concrete representations generated for the target path. Constants and magic values are added to $D_p$. Type, range, length, format, regular-expression, and encoding requirements are converted into corresponding generators or mutation rules in $G_p$. The required branch outcome determines whether generated inputs should satisfy a check or exercise its failure branch. Context-closure conditions activate mutations that account for the surrounding syntactic context. When a value constraint contains a relation among multiple values, the relation is recorded in $S_p$ to preserve consistency among generated inputs.

\noindent\textbf{Legitimacy-Constraint Mapping.} Legitimacy constraints determine how generated inputs interact with the application's validation and transformation logic. Required parameters, tokens, headers, prefixes, suffixes, and other mandatory content are bound to their corresponding request components. Keyword filtering, deletion, substitution, escaping, normalization, and encoding rules are converted into filter-aware mutation strategies that reflect the processing logic observed along the path.

\noindent\textbf{Functional-Constraint Mapping.} Functional constraints determine how generated data is delivered to the target application and how its effects are observed. HTTP methods and data locations configure $R_p$, specifying the request method and whether generated values appear in the URL path, query string, request body, header, or cookie. For state-dependent tests, the request configuration also accounts for prerequisite operations and request ordering. Response-handling constraints configure $O_p$ to inspect the relevant response content, status code, redirect, exception, or timing behavior, including effects observed through subsequent requests. Confirmation requires the security-relevant effect specified by the oracle.

\noindent\textbf{Configuration checking.} Before execution, the adapter checks that the output conforms to the configuration schema, uses supported operations, and refers to valid request locations.
Each variable binding must refer either to the initial request context or to an output declared by a preceding request step.
For a response-derived value, this check validates the producing step, extraction rule, and order of use; the concrete value is obtained when that step executes.
Each verification condition identifies its observation step and the effect to inspect.
Configurations with unsupported operations, undefined references, or invalid dependency ordering are excluded from execution.
The executor then resolves the declared bindings against the values available in the current test sequence before sending each request.

\noindent\textbf{Motivating example.}
Under the request-processing and authorization assumptions in Fig.~\ref{fig:motivating-example}, the relevant condition requires the administrative pattern to fail to match when a line terminator reaches the matcher.
In the constraint representation, $v$ identifies the request-controlled path value, $r$ records the required failed-match condition, and $e$ identifies the matching operation and authorization branch.
The generation rules account for the line-terminator condition, $R_p$ places the candidate value in the URL path, and $O_p$ requires unauthorized access rather than a failed match alone.
The concrete request shown in the example is one instantiation of these conditions; the conditions remain available to guide subsequent mutations.

\subsubsection{Engine Adaptation and Request Sequences}

\noindent\textbf{WFuzz adaptation.} Configured input locations are mapped to \texttt{FUZZ}, \texttt{FUZ2Z}, and subsequent substitution markers, with payload streams derived from $D_p$ and $G_p$~\cite{ref42}. Related fields are generated as aligned tuples satisfying $S_p$ and supplied through \texttt{zip} iteration; the relationships are established before substitution rather than inferred by WFuzz. The request method, headers, cookies, and body are instantiated from $R_p$.

\noindent\textbf{ZAP adaptation.} The adapter assigns request locations to ZAP fuzzing locations and attaches payload generators and processors~\cite{ref43}. HTTP message processors implement request-level substitutions and updates that depend on generated values or earlier responses. The engine receives the instantiated operations, while the shared configuration retains the semantic conditions and request dependencies.

\noindent\textbf{Request sequences.} Each test uses an ordered list of request steps $R_p = \langle r_1, \dots, r_k \rangle$ and a sequence-local state environment $\Sigma$ for cookies, tokens, and resource identifiers.
Before sending a request $r_i$, the executor resolves its input bindings by combining generated values from $(D_p, G_p, S_p)$ with dynamic state variables extracted into $\Sigma$ from completed predecessor steps.
After receiving a response, the specified extractors parse the required response fields and update the environment $\Sigma$ for later steps $r_j$ ($j > i$).
A missing prerequisite stops the dependent steps and results in an incomplete-execution record.
State preparation, the test request, and any subsequent observation remain in the same ordered sequence; state bindings are not exchanged between independent test sequences.

\subsubsection{Dynamic Verification}

\noindent\textbf{Observation points.} The configuration jointly uses $D_p$, $G_p$, $S_p$, and $R_p$ to instantiate concrete tests, and $O_p$ specifies where their security effect is observed.
For persistent inputs, verification includes the later request $r_{k^*}$ that reads or renders the stored value.
In the PerfreeBlog example, the update request stores the description, and the subsequent category-list request reveals how that description is rendered.
Successful storage alone is not the verification condition.
To ensure oracle reliability and avoid false alarms from generic server errors, $O_p$ instantiates deterministic, vulnerability-specific verification predicates (e.g., unescaped canary execution in DOM/HTML contexts for XSS, DBMS error or baseline-differential confirmation for SQL injection, and target file-content markers for path traversal).

\noindent\textbf{Evidence and findings.} For a tested path $p$, $E_p$ contains records that link the relevant code locations, the executed requests or request sequences $x$, and the runtime observations $o$ that satisfy $O_p$.
A required effect may occur on a normal or exception-handling path. Incomplete execution and responses without that effect do not contribute confirmed findings. Equivalent findings are deduplicated using the reporting identity defined in Section~\ref{sec:pf-metrics}, producing the final set $V$ of code locations and runtime evidence shown in Fig.~\ref{fig:overview}. Algorithm~\ref{alg:constraint_mapping} summarizes mapping and execution over the configured finite test workload.

\begin{algorithm}[t]
\small
\caption{LLM-assisted Constraint Mapping and Dynamic Verification}
\label{alg:constraint_mapping}
\SetKwInput{KwIn}{Input}
\SetKwInput{KwOut}{Output}
\SetKwComment{Tcp}{$\triangleright$~}{}
\KwIn{Retained records $\mathcal{T}$, running target $\mathcal{A}$, initial request context $\Sigma_0$, mapping model $L$, fuzzing engine $\mathcal{E}$, mutation budget $B$}
\KwOut{Verified vulnerability findings $V$}
$V\leftarrow\emptyset$\;
\ForEach{$(p,X_p,C_p)\in\mathcal{T}$}{
    $Z_p \leftarrow L(C_p, \Sigma_0)$\Tcp*[r]{map constraints under configuration schema}
    \If{$\mathrm{CheckConfig}(Z_p)$ succeeds}{
        $\mathrm{Conf}_p = (D_p,G_p,S_p,R_p,O_p) \leftarrow \mathrm{Decode}(Z_p)$\;
        $\Gamma_p \leftarrow \mathrm{BindEngine}(\mathcal{E}, D_p, G_p, S_p, R_p, B)$\Tcp*[r]{instantiate payload stream on engine $\mathcal{E}$}
        $E_p\leftarrow\emptyset$\;
        \While{$\mathrm{HasNext}(\Gamma_p)$}{
            $u \leftarrow \mathrm{NextAssignment}(\Gamma_p)$\Tcp*[r]{sample aligned tuple satisfying $(D_p, G_p, S_p)$}
            $\Sigma \leftarrow \Sigma_0$; $x \leftarrow \langle\rangle$; $o \leftarrow \langle\rangle$; $\mathit{ok} \leftarrow \mathrm{true}$\Tcp*[r]{init sequence-local state and traces}
            \ForEach{ordered step $r_i \in R_p = \langle r_1, \dots, r_k \rangle$}{
                $\mathit{req}_i \leftarrow \mathrm{BindStep}(r_i, u, \Sigma)$\Tcp*[r]{bind mutated values and predecessor outputs}
                \eIf{$\mathrm{PrereqsMet}(\mathit{req}_i, \Sigma)$}{
                    $\mathit{resp}_i \leftarrow \mathrm{Send}(\mathcal{A}, \mathit{req}_i)$; $x \leftarrow x \circ \mathit{req}_i$; $o \leftarrow o \circ \mathit{resp}_i$\;
                    $\Sigma \leftarrow \Sigma \cup \mathrm{ExtractState}(r_i, \mathit{resp}_i)$\Tcp*[r]{update sequence state for $r_j$ ($j > i$)}
                }{
                    $\mathit{ok} \leftarrow \mathrm{false}$; \textbf{break}\Tcp*[r]{abort remaining dependent steps}
                }
            }
            \If{$\mathit{ok} \land \mathrm{EvalOracle}(O_p, x, o)$}{
                $E_p\leftarrow E_p\cup\{(p,x,o)\}$\;
            }
        }
        \If{$E_p\neq\emptyset$}{
            $V\leftarrow V\cup\{(p,C_p,E_p)\}$\;
        }
    }
}
$V \leftarrow \mathrm{Deduplicate}(V)$\Tcp*[r]{deduplicate findings by reporting identity}
\Return{$V$}\;
\end{algorithm}

\section{Study Design}
\label{SEC:StudyDesign}

We evaluate PathConFuzz by addressing five research questions.

\subsection{Research Questions}
\label{sec:pf-research-questions}

\begin{itemize}
    \item 
    \textbf{RQ1: Effectiveness Evaluation.}
    Can PathConFuzz discover previously unknown vulnerabilities, and which path conditions enable it to trigger them?

    \item 
    \textbf{RQ2: Constraint-guided Testing Evaluation.}
    How accurately does PathConFuzz recover path constraints, and how does using these constraints affect vulnerability detection?
    
    \item 
    \textbf{RQ3: Component Analysis.}
    How effective are query generation and semantic filtering in preparing candidate paths for dynamic testing?

    \item 
    \textbf{RQ4: Comparative Evaluation.}
    How does PathConFuzz compare with existing approaches, and how does the choice of constraint model affect its detection results?

    \item
    \textbf{RQ5: Workload and Cost Analysis.} How do token usage and execution time vary across testing methods, project workloads, and model configurations?
\end{itemize}

\subsection{Datasets and Models}
\label{sec:pf-datasets}

The evaluation uses task-specific datasets and model configurations to assess the quality of intermediate analyses and end-to-end vulnerability detection.

The path-constraint dataset contains 1802 Java program paths: 302 vulnerability-containing paths and 1500 non-vulnerable paths.
Each constraint record specifies the constrained variable, constraint subtype, rule, and supporting program evidence.
The constraints are organized into three categories: \emph{Value Constraints}, \emph{Legitimacy Constraints}, and \emph{Functional Constraints}.

Constraint extraction is evaluated on 360 paths, with 120 paths in each of the Simple, Medium, and Complex categories.
Data are partitioned into groups that keep each project, its related versions, and near-duplicate slices together.
Two annotators independently label the paths, and a third adjudicates disagreements.
A path is classified as Complex if it contains at least four atomic conditions, normalized Boolean nesting of depth at least two, a regular-expression predicate, a compound sanitization chain, or a cross-request state dependency.
Among the remaining paths, those containing one atomic condition and one variable, with no cross-function or state dependency, are classified as Simple; the others are classified as Medium.
Slice length is recorded separately.

The main detection benchmark comprises CicadasCMS, JPress, OFCMS, PerfreeBlog, and JFinal, which contain 12, 11, 14, 12, and 23 reference vulnerabilities, respectively. 
The extended benchmark contains 21 reference vulnerabilities across ten Java subjects. 
The JFinal entry in the extended benchmark is evaluated against one reference vulnerability, whereas the main benchmark includes 23 reference vulnerabilities for JFinal.

The query corpus contains 1838 distinct target queries: 794 official CodeQL Java queries, 1024 controlled program--query pairs, and 20 real-project queries. 
These targets support 2720 supervised records, comprising 1838 query-generation, 222 structure-conditioned generation, and 660 semantic-repair records. 
The corpus-level training, validation, and test partitions contain 2214, 241, and 265 records, respectively. 
Distinct queries and supervised records are counted separately because one reference query can support more than one supervision form.

The Source and CWE base set contains 1024 records spanning eight CWE classes, 16 propagation mechanisms, and eight input variants. 
Partitioning the mechanisms into groups of 10, three, and three yields 640 training, 192 validation, and 192 test records. 
Tables~\ref{tab:t5} and~\ref{tab:t11} report results for each model on the 192 Source and CWE test tasks rather than on all 265 test records in the broader corpus.
Each evaluated task is a query-generation problem rather than a program path or vulnerability instance.

To reduce training--evaluation overlap through deduplication~\cite{ref90}, we group query data using exact hashes, normalized query bodies, structural and semantic constraints, and Java program fingerprints. 
Normalization removes comments and whitespace and normalizes literals and identifiers; token five-gram sets are compared using Jaccard similarity. 
Records connected at a threshold of 0.90 are grouped by transitive clustering. Records sharing a target query, mechanism family, or near-duplicate cluster, together with their derivatives, remain in the same split. 
This query-task grouping is separate from the project-level grouping used for path-constraint samples.

\noindent\textbf{Task-model configurations.} The model comparison includes qwen-7b~\cite{ref82}, qwen-7b(FL), CodeLlama-13B~\cite{ref83}, CodeLlama-13B(FL), gpt-5.6-terra~\cite{ref84}, claude-opus-5~\cite{ref85}, gemini-3.8-flash~\cite{ref86}, and deepseek-v4.1-flash~\cite{ref87}. The suffix \texttt{(FL)} denotes task-specific fine-tuning, and qwen-7b(FL) is the default constraint-inference model used by \PathConFuzz. Comparisons within each model family use the same inputs, prompts, and inference settings.
The terms Query model and Constraint model denote the query-generation and constraint-inference roles, respectively.
The \texttt{(FL)} configurations use separate task-specific checkpoints for these two tasks.

\noindent\textbf{Mapping configuration.} The shared mapping backend in this design is gpt-5.6-terra. It converts the selected constraint records into the engine-independent fuzzing configuration and is not additionally fine-tuned for this role. Its model identifier, mapping instruction, output schema, and decoding settings are held fixed when the constraint-inference model is varied. Thus, a PathConFuzz configuration named qwen-7b(FL) identifies its constraint-inference model rather than every model invoked by the framework. The Model entries for PathConFuzz in Tables~\ref{tab:t6} and~\ref{tab:t8} use this same convention.

For query generation, qwen-7b is fine-tuned on 1216 training records, with 64 development records used for model selection. 
We use QLoRA~\cite{ref77}: the pretrained weights are stored in 4-bit form and remain frozen, while low-rank adaptation (LoRA) parameters~\cite{ref76} are trained using bfloat16 (BF16) computation. 
Adapters are applied to the query, key, value, and output projections in attention and the gate, up, and down projections in the feed-forward layers, with rank 32, scaling parameter 64, and dropout 0.05.

Training runs for two epochs with a learning rate of $5\times10^{-5}$. 
The per-device batch size is one, and gradients are accumulated over 16 steps, giving an effective batch size of 16. 
The maximum training sequence length is 16,384 tokens.
Optimization uses paged AdamW with 8-bit optimizer states~\cite{ref77,ref78}, a warmup ratio of 0.05, and random seed 42; weighted sampling is disabled. The model used in query evaluation is selected on the development set.

The coding-agent baselines are Claude Code~\cite{ref88} with claude-opus-5 and Codex CLI~\cite{ref89} with gpt-5.6-terra. Both receive the project source code, interface descriptions, a running application instance, and test accounts. 
They use their own tool-calling workflows to plan tests, generate scripts, and execute verification.

\subsection{Experimental Environment}
\label{sec:pf-environment}

The experiments combine local program execution and model inference with access to remote model services.

The local experimental server is equipped with four NVIDIA GeForce RTX 3090 GPUs, each with 24\,GB of GDDR6X memory.
The local base models and their fine-tuned variants run on this server. CodeQL~\cite{ref75}, the testing engines, and the target Java applications are deployed in isolated environments. 
Query compilation and execution checks use CodeQL CLI 2.25.4 and version 9.1.0 of the CodeQL Java analysis library.
This toolchain is shared across model configurations in the query-generation comparison.

The gpt-5.6-terra, claude-opus-5, gemini-3.8-flash, and deepseek-v4.1-flash configurations are accessed through remote APIs.
Response time is measured on the client side and includes both network transmission and server-side processing.

\subsection{Testing Procedure}
\label{sec:pf-procedure}

The testing procedure specifies how runs are initialized, executed, and measured in project testing and independent query evaluation.

\noindent\textbf{Run initialization and completion.} Each run fixes the target version, entry points, initial requests, dictionaries, and a finite set of mutation settings. After candidate-path analysis and constraint inference, PathConFuzz uses LLM-assisted mapping to construct reusable fuzzing configurations and executes the resulting requests and state-preparation sequences.
A run terminates when the request generator and task queue have been exhausted and vulnerability verification is complete.
Experiments involving randomized generation are repeated ten times, with the database, file system, and session state restored before each run.
Confirmed-vulnerability counts and runtimes are averaged within each project; these per-project means are then summed across the project group.

\noindent\textbf{Controlled component comparisons.} Constraint-information ablations share the candidate paths, cached complete constraint outputs, initial state, mapping backend, and WFuzz engine.
Each variant supplies only its selected constraint records and associated evidence to the mapper; removed records and their evidence are excluded, and the complete path slice is not included in the mapping prompt.
The direct and structured request-generation workflows start from the same path context and use the same gpt-5.6-terra model and WFuzz engine.
The direct workflow generates request instances from this context, whereas the structured workflow first recovers constraints and then maps them to reusable configurations.
The path-filtering experiment reports CodeQL candidates and the paths retained after schema checking and semantic filtering for each of the five main projects.
Model-substitution experiments keep the static queries, gpt-5.6-terra mapping backend, mapping instruction, configuration schema, decoding settings, and execution engine fixed, replacing only the model used for path assessment and constraint inference.

\noindent\textbf{Independent methods.} The independent-method comparison includes Transfer~\cite{ref44}, Vesta~\cite{ref45}, Magneto~\cite{ref46}, EvoMaster Base~\cite{ref91}, MioHint~\cite{ref92}, WDFuzz~\cite{ref70}, Claude Code~\cite{ref88}, and Codex CLI~\cite{ref89}. GPT calls in this study use gpt-5.6-terra. Magneto, MioHint, and Codex CLI use this model in their own testing workflows; the GPT constraint-inference configuration of \PathConFuzz uses it for constraint inference as well as for the shared mapping role. Each method retains its own model interface, testing workflow, and search strategy. Web applications are tested through their native interfaces, while Java API subjects use a common driver for input adaptation, target invocation, and state restoration. The comparisons use the same initialization conditions and available input information without modifying the applications' validation or data-processing logic.

\noindent\textbf{Coding-agent execution.} The two coding agents receive the same testing instructions and available command set, and each run starts in a fresh session. Target source code and application instances remain unchanged, and generated scripts are stored in separate working directories. After each run, the application state is restored and the project session is cleared. The agents autonomously inspect source code, execute tests, and examine feedback.
A run is considered complete once the final report has been submitted and all test processes have terminated; abnormal exits are recorded separately.
Findings are replayed against the original target for verification, and branch coverage is collected by the same external observer.

\noindent\textbf{Resource accounting.} Project runtime is measured from target loading to completion of vulnerability verification and report generation, including static analysis, model calls, configuration adaptation, and dynamic testing. Model usage includes query generation, constraint inference, and LLM-assisted mapping whenever those calls occur within the measured run; input and output tokens are accumulated separately. HTTP request counts include authentication, state preparation, test execution, and result observation. Independent query evaluation and project testing are measured separately.

\noindent\textbf{Query retrieval context.} The query-generation comparison uses retrieval-augmented generation (RAG), with retrieved examples incorporated into the model input~\cite{ref79}. The retrieval library contains 640 training program--query pairs. For each test task, retrieval first selects candidates with the same requested CWE and then ranks them by the similarity between their Java source and the target source using term frequency--inverse document frequency (TF-IDF) representations. The three highest-ranked pairs are included as examples in the prompt together with the target source and requested vulnerability type. Every model receives the same retrieved examples for a given task. Validation and test records are excluded from the retrieval library; the target's reference query and fixed source are used for evaluation, not supplied to the generator.

\noindent\textbf{Query evaluation.}
Each of the 192 test tasks is scored using a single first-round candidate generated at temperature 0.
Compilation and execution results are used to assess that candidate and are not returned to the model for revision. Thus, the query comparison does not perform feedback-repair rounds. Interface-failure retries are recorded separately from feedback-based query revision.

\subsection{Evaluation Metrics}
\label{sec:pf-metrics}

We evaluate intermediate analysis quality separately from confirmed vulnerabilities and resource consumption.

\subsubsection{Vulnerability detection}
We measure confirmed vulnerabilities and branch coverage.
Known vulnerabilities are counted by reference instance, while previously unknown findings are deduplicated by independent root cause. 
Confirmation requires a security-relevant effect produced by concrete tests.
For repeated project tests, we report the mean number of confirmed vulnerabilities across ten runs for each project. Benchmark-level totals are obtained by summing these per-project means.
Branch coverage is measured over the same application bytecode scope and averaged equally across projects when reporting benchmark-level coverage.

\subsubsection{Constraint extraction}
We use precision, recall, and F1 to evaluate the structured constraints produced by the constraint-inference model. 
Predicted conditions are matched one-to-one with reference conditions based on variable identity and scope, rule values, branch polarity, and transformation order. 
Correct matches, incorrect or redundant predictions, and omitted reference conditions are counted as $\mathrm{TP}$, $\mathrm{FP}$, and $\mathrm{FN}$, respectively. 
The metrics are calculated as
\[
\mathrm{Precision} = \frac{\mathrm{TP}}{\mathrm{TP}+\mathrm{FP}},
\qquad
\mathrm{Recall} = \frac{\mathrm{TP}}{\mathrm{TP}+\mathrm{FN}},
\qquad
F_1 = \frac{2\mathrm{TP}}{2\mathrm{TP}+\mathrm{FP}+\mathrm{FN}}.
\]
Overall scores pool the matching counts across all paths; each complexity category is also evaluated separately.

JSON Validity is the proportion of responses conforming to the prescribed output schema.
A malformed response is treated as an empty prediction, and its reference conditions are counted as omissions.

\subsubsection{Query generation}
The Format passes and Compilation passes columns report the numbers of outputs that pass the required query-format and CodeQL compilation checks, respectively.
Query validity additionally requires all applicable task-specific checks: behavior on pre-fix and post-fix program versions, the structure of returned results, reported code locations, matching of expected analysis endpoints, and counterfactual conditions. 
The Valid queries column reports the number of queries that pass every applicable check. 
The valid-query rate is this count divided by all 192 Source and CWE test tasks, including tasks whose outputs fail a check.

\subsubsection{Resource consumption}
Resource metrics include input and output tokens, HTTP request counts, mean response time, and project runtime.
Mean response time is the average client-measured duration of complete query-generation responses, including network transmission and server-side processing.

Each run includes all model calls that incur usage, including failed calls and retries.
Coding-agent usage also includes tool feedback, session summaries, and subtask calls; duplicate usage records for the same model call are counted only once.
Project resource usage is averaged over ten runs and then summed across the five projects.
Total token usage is the sum of input and output token counts before display rounding.

Project-level token usage is reported in millions, denoted by M ($10^6$ tokens); the independent query batch retains cumulative token counts.
Mean confirmed-vulnerability counts are reported to one decimal place. Percentage metrics, runtimes, and token usage expressed in millions are reported to two decimal places. Discrete counts are reported as integers. Rounding is applied only when displaying the final aggregated results.

\section{Results and Discussion}
\label{SEC:ResultsDiscussions}

This section reports and analyzes the experimental results for the five research questions.

\subsection{Effectiveness Evaluation (RQ1)}
\label{sec:pf-rq1}

RQ1 examines the discovery of previously unknown vulnerabilities and the path conditions required to trigger them.

Table~\ref{tab:t1} lists 16 previously unknown vulnerabilities that have been assigned CVE identifiers, covering SQL injection, cross-site scripting, and directory traversal.
The following cases illustrate how path constraints help trigger vulnerabilities involving persistent inputs and exception responses.

\begin{table}[!htbp]
\centering
\caption{Previously unknown vulnerabilities with assigned CVE identifiers.}
\label{tab:t1}
\scriptsize
\renewcommand{\arraystretch}{1.08}
\setlength{\tabcolsep}{3pt}
\begin{tabular}{@{}llll@{}}
\toprule
\textbf{Project} & \textbf{Vulnerability type} & \textbf{Program location} & \textbf{CVE ID} \\
\midrule
bbs & SQL Injection & HelpServiceBean & CVE-2025-51028 \\
\midrule
OFCMS & SQL Injection & ReprotAction & CVE-2025-51034 \\
\midrule
PerfreeBlog & Directory Traversal & getThemeFilesByName & CVE-2025-29420 \\
\midrule
\multirow{4}{*}{JPress} 
& 
\multirow{4}{*}{SQL Injection; Cross-site Scripting} 
 & HttpProxy & CVE-2025-51031 \\
 &  & InstallController & CVE-2025-51035 \\
 &  & FieldInfo & CVE-2025-51038 \\
 &  & JPressOptions & CVE-2025-51039 \\
\midrule
\multirow{3}{*}{PerfreeBlog} 
& \multirow{3}{*}{Cross-site Scripting}  & ArticleUtils & CVE-2025-51017 \\
 &  & CategoryController & CVE-2025-51018 \\
 &  & OptionCacheService & CVE-2025-51020 \\
\midrule
\multirow{6}{*}{CicadasCMS} 
& 
\multirow{6}{*}{SQL Injection; Cross-site Scripting}& DbTableAssistantService & CVE-2025-51033 \\
 &  & ControllerUtil & CVE-2025-51022 \\
 &  & ContentController & CVE-2025-51023 \\
 &  & AdController & CVE-2025-51024 \\
 &  & FrientlinkController & CVE-2025-51026 \\
 &  & HttpProxy & CVE-2025-51027 \\
\bottomrule
\end{tabular}
\end{table}

\noindent\textbf{Persistent input and cross-request triggering.}
The category-update endpoint in PerfreeBlog checks permissions, required fields, and alias consistency before storing the description field \texttt{desc} in the database.
The vulnerability is triggered when a subsequent category-list request reads \texttt{category.desc} and inserts it into HTML; browser-side script execution provides the confirmation evidence.
Triggering the vulnerability requires an update request that satisfies the business conditions, followed by a request for the page that reads the stored data.
Inspecting only the immediate response to the update request misses the security effect of subsequent rendering.
PathConFuzz maps the update conditions, input interpretation context, and observation point into a fuzzing configuration that connects the state-changing operation to the later read.

\noindent\textbf{Exception branches and output context.}
CicadasCMS binds \texttt{status} to an integer.
A non-integer input causes a binding exception whose message is propagated to the error response.
When the exception handler selects an HTML response and detailed error display is enabled, the message is interpreted by the page and triggers script execution.
Inputs conforming to the integer type follow the normal processing path and do not exercise this exception branch.
PathConFuzz preserves the condition for type-conversion failure and connects error-message propagation with the response format to generate tests for the exception-handling path.

The two cases distinguish the conditions needed to reach the relevant operation from the point at which its security effect becomes observable: the later rendering request in PerfreeBlog and the exception response in CicadasCMS.

\noindent\textbf{Answer to RQ1.} PathConFuzz discovers 17 previously unknown vulnerabilities, 16 of which have received CVE identifiers. 
The cases demonstrate the importance of preserving cross-request dependencies and failure-branch conditions together with the corresponding observation points.

\subsection{Constraint-guided Testing Evaluation (RQ2)}
\label{sec:pf-rq2}

RQ2 examines constraint-extraction quality across semantic complexity levels and the effect of recovered constraints on request generation and vulnerability discovery.

\subsubsection{Impact on the Base Testing Engines}
\label{sec:pf-engines}

Table~\ref{tab:t2} compares WFuzz and ZAP with their corresponding PathConFuzz configurations.

\begin{table}[!htbp]
\centering
\caption{Detection results for the base testing engines and PathConFuzz. All rows report per-project means of confirmed-vulnerability counts over ten runs; Total sums the project entries. None denotes an engine configuration used without PathConFuzz constraint guidance.}
\label{tab:t2}
\scriptsize
\begin{tabular}{@{}llcccccc@{}}
\toprule
\textbf{Engine} & \textbf{Constraint model} & \textbf{CicadasCMS} & \textbf{JPress} & \textbf{OFCMS} & \textbf{PerfreeBlog} & \textbf{JFinal CMS} & \textbf{Total} \\
\midrule
WFuzz & None & 1 & 0 & 2 & 1 & 8 & 12 \\
WFuzz & CodeLlama-13B(FL) & 6.4 & 6.2 & 6.5 & 7.1 & 15.4 & 41.6 \\
\textbf{WFuzz} & \textbf{qwen-7b(FL)} & \textbf{9.8} & \textbf{9.6} & \textbf{10.4} & \textbf{10.7} & \textbf{19.9} & \textbf{60.4} \\
\midrule
ZAP & None & 3 & 5 & 3 & 2 & 18 & 31 \\
ZAP & CodeLlama-13B(FL) & 6.8 & 5.7 & 6.9 & 6.6 & 15.2 & 41.2 \\
\textbf{ZAP} & \textbf{qwen-7b(FL)} & \textbf{10.0} & \textbf{9.2} & \textbf{10.0} & \textbf{10.0} & \textbf{18.8} & \textbf{58.0} \\
\bottomrule
\end{tabular}
\end{table}

Constraint guidance increases the total number of confirmed vulnerabilities for both engines.
With qwen-7b(FL), the WFuzz-based configuration reaches 60.4, compared with 12 for standalone WFuzz, while the ZAP-based configuration reaches 58.0, compared with 31 for standalone ZAP.
The effects vary across model--project combinations: on JFinal CMS, the ZAP configuration using CodeLlama-13B(FL) confirms 15.2 vulnerabilities, fewer than the 18.0 confirmed by standalone ZAP, whereas the qwen-7b(FL) configuration exceeds the baseline with 18.8.
Path constraints supply parameter locations, value requirements, and processing order beyond dictionary fragments, and their recovery quality affects the resulting tests. 
Separating constraint mapping from request execution enables this guidance to be used with both engines.

\subsubsection{Constraint-Extraction Quality}
\label{sec:pf-extraction}

Table~\ref{tab:t3} compares constraint recovery by eight models on the same paths and evaluates the effect of compact path slicing ($X_p$) against unpruned enclosing methods (\emph{w/o Path Slicing}) and raw taint-step nodes without backward dependency or guard expansion (\emph{w/o Guard \& Data-Flow Expansion}).

\begin{table}[!htbp]
\centering
\caption{Constraint-extraction results on 360 paths.}
\label{tab:t3}
\footnotesize
\begin{tabular}{@{}lcccc@{}}
\toprule
\textbf{Constraint model} & \shortstack[c]{\textbf{JSON Validity}} & \textbf{Precision} & \textbf{Recall} & \textbf{F1} \\
\midrule
qwen-7b & 82.78\% & 49.46\% & 38.33\% & 43.19\% \\
\textbf{qwen-7b(FL)} & \textbf{99.17\%} & \textbf{88.45\%} & \textbf{86.75\%} & \textbf{87.59\%} \\
CodeLlama-13B & 62.50\% & 48.53\% & 27.50\% & 35.11\% \\
CodeLlama-13B(FL) & 98.61\% & 70.72\% & 65.42\% & 67.97\% \\
gpt-5.6-terra & 98.33\% & 64.55\% & 59.17\% & 61.74\% \\
claude-opus-5 & 81.67\% & 56.25\% & 37.50\% & 45.00\% \\
gemini-3.8-flash & 97.78\% & 56.28\% & 50.42\% & 53.19\% \\
deepseek-v4.1-flash & 93.89\% & 62.50\% & 56.25\% & 59.21\% \\
\midrule
qwen-7b(FL) w/o Path Slicing (Full Methods) & 94.17\% & 71.40\% & 64.58\% & 67.82\% \\
qwen-7b(FL) w/o Guard \& Data-Flow Expansion & 98.89\% & 78.12\% & 61.25\% & 68.67\% \\
\bottomrule
\end{tabular}
\end{table}

Task-specific fine-tuning improves constraint recovery for both local model families, increasing F1 from 43.19\% to 87.59\% for qwen-7b and from 35.11\% to 67.97\% for CodeLlama-13B. 
The qwen-7b(FL) configuration achieves the highest precision (88.45\%), recall (86.75\%), and F1 among the evaluated models. 
Its F1 also exceeds the 61.74\% achieved by gpt-5.6-terra, the strongest general-purpose configuration, while their JSON Validity scores are similar at 99.17\% and 98.33\%. 
These results highlight the contribution of path-level supervision to recovering the semantic conditions required by the target paths.
Moreover, replacing the compact path slice $X_p$ with unpruned methods introduces irrelevant branch noise that lowers Precision to 71.40\% (67.82\% F1), whereas omitting backward data-flow and guard expansion misses key validation checks and reduces Recall to 61.25\% (68.67\% F1), confirming the effectiveness of path slicing.

\subsubsection{Semantic Complexity}
\label{sec:pf-complexity}

We examine how constraint-extraction F1 varies across paths with different semantic complexity.

\begin{figure}[!htbp]
\centering
\includegraphics[width=0.85\linewidth]{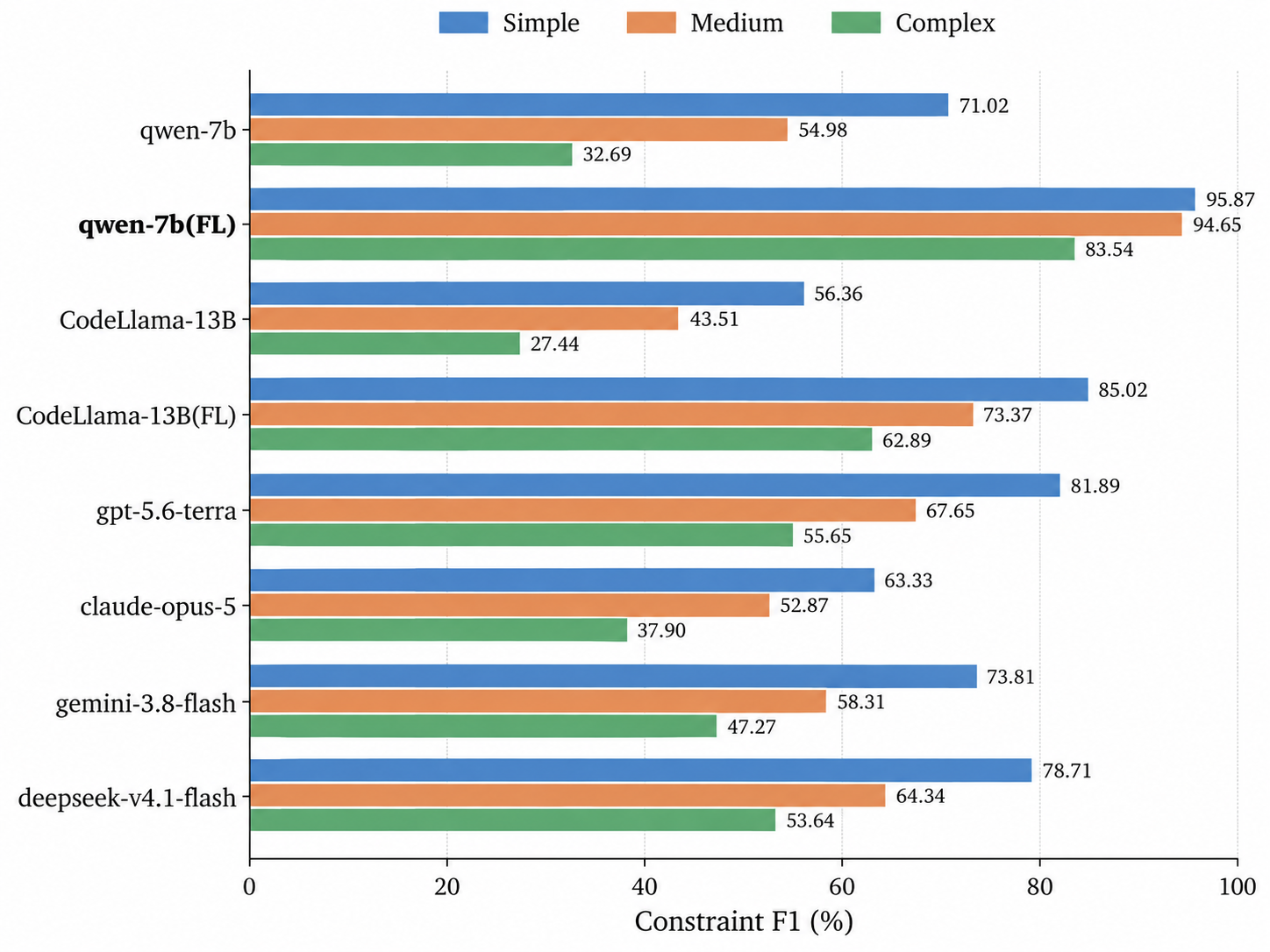}
\caption{Constraint-extraction F1 by semantic complexity.
Simple, Medium, and Complex each contain 120 paths.}
\label{fig:f4}
\end{figure}

Figure~\ref{fig:f4} shows lower F1 on Complex paths than on Simple paths for every evaluated model, with a smaller difference for qwen-7b(FL) than for the other models.
Conditions on Simple paths are often localized to type or range checks.
Complex paths require several operations to be interpreted jointly, such as distinguishing the input requirements of substitution followed by validation from those of validation followed by substitution.
The comparatively high F1 of qwen-7b(FL) on Complex paths reflects the value of path-level training for recovering distributed conditions.
The remaining decline on complex paths highlights the additional difficulty of operation ordering and cross-function dependencies.

\subsubsection{Constraint-Information Ablation}
\label{sec:pf-ablation}

Table~\ref{tab:t4} summarizes controlled comparisons of constraint information and request-generation strategies. 
The five information groups describe the information supplied to test generation, rather than replacing the three semantic constraint categories defined in the method. Each addition introduces one group into the base configuration, and each removal excludes one group from the complete configuration; additions are not cumulative. All constraint-information variants are derived from the same cached constraint output. 
In these rows, Guidance source identifies the constraint-inference model, while the mapping backend remains fixed. 
The base configuration uses the shared candidate paths without extracted conditions and is distinct from the standalone WFuzz baseline in Table~\ref{tab:t2}.

\begin{table}[!htbp]
\centering
\caption{Constraint information and request-generation strategies.}
\label{tab:t4}
\scriptsize
\begin{tabular}{@{}lllcc@{}}
\toprule
\textbf{Comparison}
& \textbf{Configuration}
& \textbf{Guidance source}
& \makecell[cc]{\textbf{Mean confirmed}\\\textbf{vulnerabilities}}
& \textbf{Branch coverage} \\
\midrule
\multirow{11}{*}{\makecell[l]{Constraint\\information}}
 & Base configuration & \makecell[cl]{No extracted\\conditions} & 28.6 & 42.47\% \\
 & Add structure and types & qwen-7b(FL) & 36.8 & 47.83\% \\
 & Add value conditions & qwen-7b(FL) & 35.4 & 46.18\% \\
 & Add sanitization and transformations & qwen-7b(FL) & 36.9 & 46.03\% \\
 & Add cross-field relations and context & qwen-7b(FL) & 38.2 & 47.12\% \\
 & Add state and request functionality & qwen-7b(FL) & 42.3 & 49.57\% \\
 & Remove structure and types & qwen-7b(FL) & 48.6 & 53.74\% \\
 & Remove value conditions & qwen-7b(FL) & 51.4 & 55.28\% \\
 & Remove sanitization and transformations & qwen-7b(FL) & 50.8 & 57.83\% \\
 & Remove cross-field relations and context & qwen-7b(FL) & 47.2 & 54.02\% \\
 & Remove state and request functionality & qwen-7b(FL) & 45.6 & 52.57\% \\
\midrule
\multirow{4}{*}{\makecell[l]{Request\\generation}}
 & Deterministic extraction & Deterministic extraction & 37.4 & 48.23\% \\
 & Direct request generation & gpt-5.6-terra & 44.2 & 52.76\% \\
 & Structured constraint mapping & gpt-5.6-terra & 53.2 & 58.13\% \\
 & Reference-constraint mapping & Reference annotations & 65.1 & 63.19\% \\
\midrule
\textbf{} & \textbf{Full PathConFuzz} & \textbf{qwen-7b(FL)} & \textbf{60.4} & \textbf{61.43\%} \\
\bottomrule
\end{tabular}
\end{table}

State and request functionality has the largest effect among the information groups tested through removal: excluding it reduces the confirmed-vulnerability total from 60.4 to 45.6.
Removing sanitization and transformation information reduces the confirmed-vulnerability total from 60.4 to 50.8 and branch coverage from 61.43\% to 57.83\%.
The mapper uses these conditions to account for how filtering, substitution, and encoding change input values before they reach sensitive operations.
This guidance complements request structure and state information by preserving the value requirements of the target path during mutation.

\subsubsection{Constraint Representation and Request Generation}
\label{sec:pf-request-generation}

Table~\ref{tab:t4} compares direct request generation with the structured-constraint workflow using gpt-5.6-terra, the same initial path context, and the WFuzz engine.
The direct workflow generates request instances, whereas the structured workflow recovers constraints, maps them to a configuration, and reuses that configuration during test generation.
The structured workflow increases the sum of per-project mean confirmed-vulnerability counts from 44.2 to 53.2 and branch coverage from 52.76\% to 58.13\%.
These results favor reusable constraint-guided testing over direct request generation under the shared model and execution engine.

Structured mapping preserves value ranges, field relations, and transformation requirements as rules that remain active during subsequent mutations. 
This reuse carries path-specific guidance across multiple test inputs, extending the role of the model beyond producing individual requests.
Reference-constraint mapping further increases the confirmed-vulnerability total to 65.1, indicating that improving the recovered conditions provides additional detection gains through the same mapping mechanism.

\noindent\textbf{Answer to RQ2.} 
Task-specific fine-tuning improves constraint recovery, and using the recovered constraints increases the confirmed-vulnerability total with both evaluated engines. 
The controlled request-generation comparison supports retaining path conditions as reusable rules rather than relying only on individual generated requests, while the information ablation shows the contribution of combining value, relational, and state requirements.

\subsection{Component Analysis (RQ3)}
\label{sec:pf-rq3}

RQ3 evaluates query-generation quality and the candidate-path reduction achieved before dynamic testing.

\subsubsection{Fine-tuning and Query Generation}
\label{sec:pf-query-quality}

Table~\ref{tab:t5} compares query-generation quality across base, task-fine-tuned, and general-purpose models on the same 192 Source and CWE test tasks.

All models receive the same task inputs and retrieved examples under the procedure described in Section~\ref{sec:pf-procedure}; the comparison varies the model configuration rather than the retrieval context.

\begin{table}[!htbp]
\centering
\caption{RAG-assisted query-generation quality on 192 tasks per model.}
\label{tab:t5}
\footnotesize
\begin{tabular}{@{}lcccc@{}}
\toprule
\textbf{Query model} & \shortstack[c]{\textbf{Format passes}} & \shortstack[c]{\textbf{Compilation passes}} & \shortstack[c]{\textbf{Valid queries}} & \shortstack[c]{\textbf{Valid-query rate}} \\
\midrule
qwen-7b & 160 & 115 & 69 & 35.94\% \\
\textbf{qwen-7b(FL)} & \textbf{190} & \textbf{180} & \textbf{131} & \textbf{68.23\%} \\
CodeLlama-13B & 120 & 77 & 41 & 21.35\% \\
CodeLlama-13B(FL) & 188 & 163 & 116 & 60.42\% \\
gpt-5.6-terra & 192 & 175 & 109 & 56.77\% \\
claude-opus-5 & 57 & 52 & 39 & 20.31\% \\
gemini-3.8-flash & 192 & 133 & 89 & 46.35\% \\
deepseek-v4.1-flash & 186 & 148 & 100 & 52.08\% \\
\bottomrule
\end{tabular}
\end{table}

Task-specific fine-tuning increases the number of valid queries from 69 to 131 for qwen-7b and from 41 to 116 for CodeLlama-13B under identical tasks and retrieved examples.
These count differences correspond to valid-query-rate increases of 32.29 and 39.06 percentage points, respectively, computed over the common denominator of 192 tasks. 
Compilation remains an intermediate check: 180 qwen-7b(FL) queries compile, but only 131 satisfy all validity criteria. 
Both gpt-5.6-terra and gemini-3.8-flash pass the format check on every task, while claude-opus-5 passes it on 57 tasks.
The separate checks thus distinguish output-format limitations from failures under the remaining query criteria.

\subsubsection{Semantic Filtering of Candidate Paths}
\label{sec:pf-path-filtering}

\begin{figure}[!htbp]
    \centering
    \includegraphics[width=0.85\linewidth]{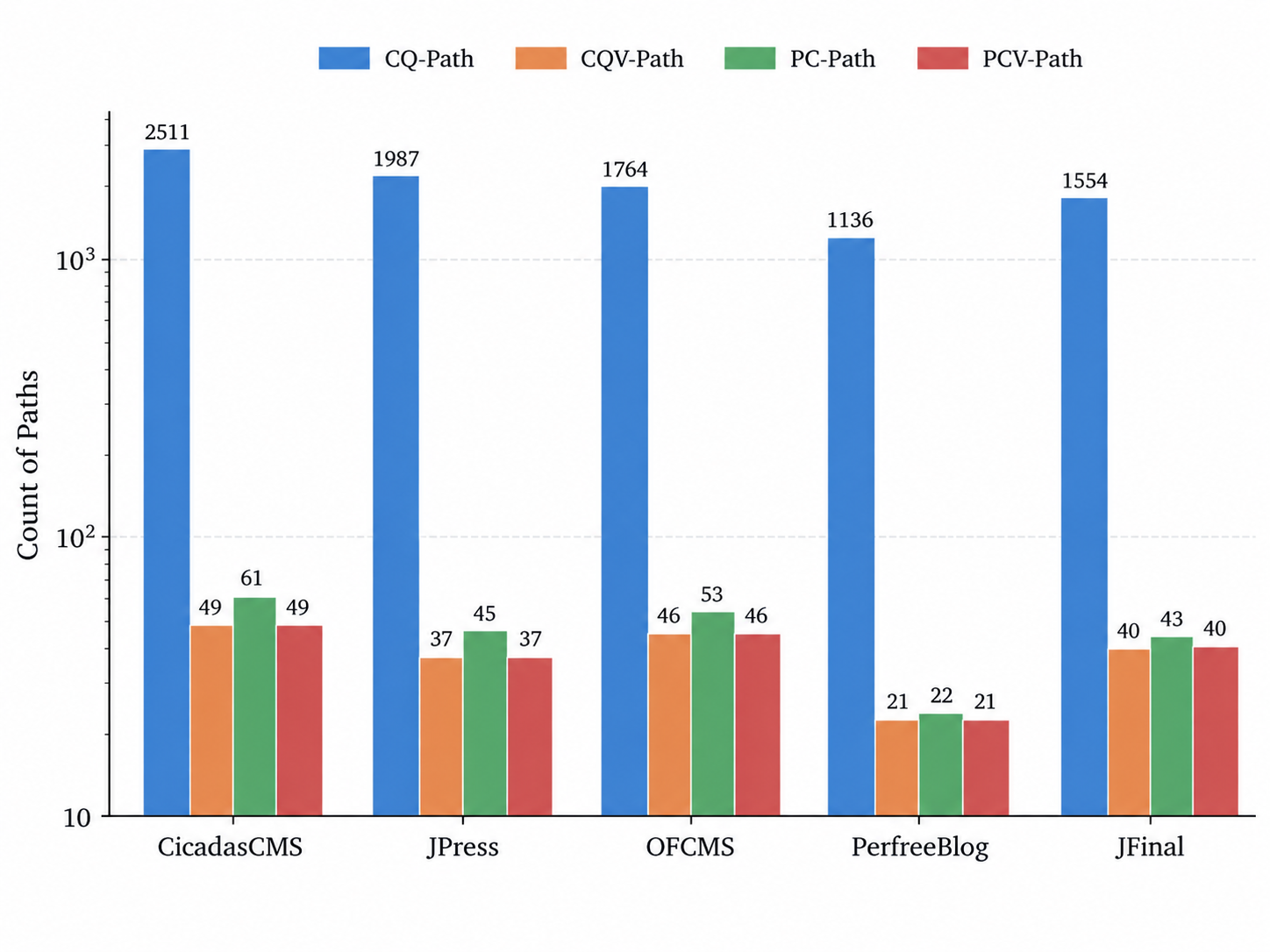}
    \caption{Candidate-path reduction in the five main web projects.
    The vertical axis uses a logarithmic scale; values are shown above the bars.}
    \label{fig:f5}
    \label{fig:path-funnel}
\end{figure}

Figure~\ref{fig:f5} compares the CodeQL candidate paths with the paths retained for dynamic testing in the five main web projects.
CQ-Path denotes all paths produced by CodeQL, and PC-Path denotes the subset retained after schema checking and semantic filtering.
CQV-Path and PCV-Path denote the reported vulnerability-related path counts within these two sets, respectively.
These path-level counts describe candidate retention before dynamic testing and are distinct from the deduplicated confirmed-vulnerability counts.

Schema checking and semantic filtering reduce the candidate set passed to dynamic testing in all five projects.
For each project, the figure reports equal vulnerability-related path counts before and after filtering, while the retained candidate set is much smaller.
Path assessment uses validation conditions and data transformations to focus subsequent request generation on the retained paths.

\noindent\textbf{Answer to RQ3.} Task-specific fine-tuning improves query-generation quality, with qwen-7b(FL) producing 131 valid queries on the 192 test tasks. Semantic filtering then reduces the candidate workload passed to dynamic testing across all five main projects.

\subsection{Comparative Evaluation (RQ4)}
\label{sec:pf-rq4}

RQ4 compares \PathConFuzz with existing approaches and examines how its detection results vary with the constraint model.

\subsubsection{Independent Methods and Coding Agents}
\label{sec:pf-methods-agents}
\label{sec:coding-agents}

Table~\ref{tab:t6} compares specialized testing methods and general-purpose coding agents on the ten extended Java subjects. Magneto, MioHint, and Codex CLI use gpt-5.6-terra, while Claude Code uses claude-opus-5.

\begin{table}[!htbp]
\centering
\caption{Confirmed vulnerabilities on the ten extended Java subjects.}
\label{tab:t6}
\scriptsize
\setlength{\tabcolsep}{2pt}
\begin{tabular}{@{}llccccccccccc@{}}
\toprule
\textbf{Method} & \textbf{Model} & \makecell[cc]{\textbf{PLMCode}\\\textbf{Template}} & \makecell[cc]{\textbf{rpki-}\\\textbf{commons}} & \textbf{twirl} & \textbf{weblaf} & \textbf{WxJava} & \makecell[cc]{\textbf{knet}\\\textbf{builder}} & \makecell[cc]{\textbf{JFinal}\\\textbf{framework}} & \makecell[cc]{\textbf{geek-}\\\textbf{framework}} & \makecell[cc]{\textbf{base-}\\\textbf{starter}} & \textbf{Mirage} & \textbf{Total} \\
\midrule
\makecell[cl]{Reference\\vulnerabilities} & / & 3 & 3 & 3 & 3 & 3 & 2 & 1 & 1 & 1 & 1 & 21 \\
\midrule
Transfer & None & 3 & 2 & 1 & 2 & 2 & 1 & 0 & 0 & 0 & 0 & 11 \\
Vesta & None & 3 & 3 & 3 & 3 & 1 & 2 & 0 & 0 & 0 & 0 & 15 \\
Magneto & gpt-5.6-terra & 3 & 3 & 3 & 3 & 0 & 2 & 0 & 1 & 1 & 0 & 16 \\
\makecell[cl]{EvoMaster\\Base} & None & 2 & 1 & 1 & 1 & 2 & 1 & 0 & 0 & 1 & 0 & 9 \\
MioHint & gpt-5.6-terra & 3 & 2 & 2 & 2 & 2 & 2 & 0 & 1 & 1 & 0 & 15 \\
WDFuzz & None & 3 & 2 & 2 & 3 & 2 & 2 & 1 & 1 & 1 & 0 & 17 \\
\midrule
Claude Code & claude-opus-5 & 3 & 2 & 2 & 2 & 2 & 1 & 0 & 1 & 1 & 0 & 14 \\
Codex CLI & gpt-5.6-terra & 2 & 2 & 1 & 2 & 2 & 1 & 0 & 1 & 1 & 0 & 12 \\
\midrule
PathConFuzz & \makecell[cl]{CodeLlama-13B\\(FL)} & 2 & 2 & 2 & 2 & 2 & 1 & 0 & 1 & 1 & 1 & 14 \\
\textbf{PathConFuzz} & \textbf{qwen-7b(FL)} & \textbf{3} & \textbf{3} & \textbf{3} & \textbf{3} & \textbf{3} & \textbf{2} & \textbf{0} & \textbf{1} & \textbf{1} & \textbf{1} & \textbf{20} \\
\bottomrule
\end{tabular}
\end{table}

PathConFuzz with qwen-7b(FL) confirms 20 of the 21 reference vulnerabilities, surpassing WDFuzz and Magneto, which confirm 17 and 16, respectively, and achieving the highest total in Table~\ref{tab:t6}.
It confirms all reference vulnerabilities in nine of the ten subjects, showing that its detection advantage extends across the benchmark.

Claude Code and Codex CLI confirm 14 and 12 vulnerabilities, respectively. PathConFuzz uses static slices to recover target-specific field relations, value requirements, and request prerequisites, which remain available to guide repeated mutations. The comparison shows the effectiveness of this dedicated constraint-guided workflow alongside general-purpose coding-agent workflows.

Both PathConFuzz configurations confirm the Mirage instance missed by the external baselines. WDFuzz confirms the JFinal framework instance missed by PathConFuzz, showing complementary strengths at the project level.

\subsubsection{Model Substitution within PathConFuzz}
\label{sec:pf-model-substitution}

Table~\ref{tab:t7} compares per-project vulnerability confirmation across constraint-inference models while fixing the static queries, gpt-5.6-terra mapping backend, and WFuzz execution procedure.

\begin{table}[!htbp]
\centering
\caption{Model substitution within PathConFuzz.}
\label{tab:t7}
\small
\renewcommand{\arraystretch}{1.08}
\setlength{\tabcolsep}{3.5pt}
\begin{tabular}{@{}lcccccc@{}}
\toprule
\textbf{Constraint model} & \textbf{CicadasCMS} & \textbf{JPress} & \textbf{OFCMS} & \textbf{PerfreeBlog} & \textbf{JFinal CMS} & \textbf{Total} \\
\midrule
qwen-7b & 5.6 & 4.3 & 5.1 & 5.4 & 11.4 & 31.8 \\
\textbf{qwen-7b(FL)} & \textbf{9.8} & \textbf{9.6} & \textbf{10.4} & \textbf{10.7} & \textbf{19.9} & \textbf{60.4} \\
CodeLlama-13B & 3.8 & 2.7 & 3.9 & 3.7 & 10.2 & 24.3 \\
CodeLlama-13B(FL) & 6.4 & 6.2 & 6.5 & 7.1 & 15.4 & 41.6 \\
gpt-5.6-terra & 9.5 & 8.4 & 9.1 & 9.4 & 16.8 & 53.2 \\
claude-opus-5 & 6.4 & 4.9 & 6.0 & 5.8 & 13.1 & 36.2 \\
gemini-3.8-flash & 7.2 & 5.8 & 6.7 & 7.0 & 14.5 & 41.2 \\
deepseek-v4.1-flash & 7.8 & 6.6 & 7.6 & 7.6 & 15.2 & 44.8 \\
\bottomrule
\end{tabular}
\end{table}

With the static queries, shared mapping backend, and WFuzz engine fixed, fine-tuning the constraint-inference model increases the sum of the per-project mean confirmed-vulnerability counts from 31.8 to 60.4 for qwen-7b and from 24.3 to 41.6 for CodeLlama-13B.
Both model families improve on every project, and qwen-7b(FL) achieves the highest mean in each project.
The consistent gains show the value of task-specific path assessment and constraint recovery for end-to-end vulnerability discovery.

\noindent\textbf{Answer to RQ4.} PathConFuzz achieves the highest confirmed-vulnerability total on the extended benchmark.
Comparisons within the framework further show that task-specific model adaptation improves detection across all five main projects.

\subsection{Workload and Cost Analysis (RQ5)}
\label{sec:pf-rq5}

RQ5 examines how token usage and project runtime relate to testing workloads and detection outcomes and how mean response time varies in query generation.

\subsubsection{Project Resource Consumption across Methods}
\label{sec:pf-method-costs}

Table~\ref{tab:t8} reports mean confirmed-vulnerability counts, branch coverage, token usage, and project runtime for the five main web projects.
Input, output, and total token usage are reported in millions.
Configurations that do not invoke a model have zero token usage.

\begin{table}[!htbp]
\centering
\caption{Detection effectiveness and resource consumption over the five main projects.}
\label{tab:t8}
\small
\renewcommand{\arraystretch}{1.15}
\setlength{\tabcolsep}{2.2pt}
\begin{tabular}{@{}llccccc@{}}
\toprule
\textbf{Method} & \textbf{Model} & \makecell[cc]{\textbf{Mean confirmed}\\\textbf{vulnerabilities}} & \makecell[cc]{\textbf{Branch}\\\textbf{coverage}} & \makecell[cc]{\textbf{Input/Output}\\\textbf{tokens (M)}} & \makecell[cc]{\textbf{Total}\\\textbf{tokens (M)}} & \makecell[cc]{\textbf{Project}\\\textbf{runtime (s)}} \\
\midrule
Transfer & None & 33.4 & 45.23\% & 0.00/0.00 & 0.00 & 24,821.74 \\
Vesta & None & 44.8 & 52.68\% & 0.00/0.00 & 0.00 & 29,316.80 \\
Magneto & gpt-5.6-terra & 50.6 & 58.73\% & 2.64/0.48 & 3.12 & 34,994.05 \\
EvoMaster Base & None & 40.7 & 60.04\% & 0.00/0.00 & 0.00 & 26,658.26 \\
MioHint & gpt-5.6-terra & 49.6 & 65.08\% & 4.32/0.72 & 5.04 & 31,345.80 \\
WDFuzz & None & 54.2 & 62.37\% & 0.00/0.00 & 0.00 & 19,710.82 \\
\midrule
Claude Code & claude-opus-5 & 22.4 & 47.93\% & 12.83/1.62 & 14.45 & 68,579.52 \\
Codex CLI & gpt-5.6-terra & 26.8 & 50.57\% & 11.63/1.83 & 13.46 & 76,555.60 \\
\midrule
PathConFuzz & CodeLlama-13B(FL) & 41.6 & 52.83\% & 3.23/0.78 & 4.01 & 18,023.85 \\
PathConFuzz & gpt-5.6-terra & 53.2 & 58.13\% & 3.32/1.06 & 4.38 & 36,374.84 \\
\textbf{PathConFuzz} & \textbf{qwen-7b(FL)} & \textbf{60.4} & \textbf{61.43\%} & \textbf{3.11/0.66} & \textbf{3.77} & \textbf{12,699.24} \\
\bottomrule
\end{tabular}
\end{table}

PathConFuzz with qwen-7b(FL) achieves both the highest confirmed-vulnerability total and the shortest runtime in Table~\ref{tab:t8}.
Compared with WDFuzz, the strongest independent method in terms of confirmed-vulnerability count, PathConFuzz increases the total from 54.2 to 60.4 while reducing the runtime from 19,710.82 to 12,699.24 seconds.

With gpt-5.6-terra as its constraint-inference model, \PathConFuzz obtains a confirmed-vulnerability total of 53.2, compared with 50.6 for Magneto, 49.6 for MioHint, and 26.8 for Codex CLI. Relative to Magneto, this configuration uses more tokens (4.38 M versus 3.12 M) and has a longer project runtime (36,374.84 versus 34,994.05 seconds). It therefore trades additional model usage and execution time for a higher confirmed-vulnerability total than Magneto.

The default configuration uses 3.77 M tokens, compared with 14.45 M for Claude Code and 13.46 M for Codex CLI, and confirms more vulnerabilities than either agent.
PathConFuzz retains the inferred conditions in a reusable configuration, allowing the analysis of a single path to guide the generation and mutation of multiple requests.
This organization connects model-based program analysis to sustained test generation.

\subsubsection{Project Workload and Runtime}
\label{sec:pf-scale}

Table~\ref{tab:t9} reports the workload and resource consumption of PathConFuzz with qwen-7b(FL) for each of the five main projects.

\begin{table}[!htbp]
\centering
\caption{Per-project workload and costs of PathConFuzz with qwen-7b(FL).
Resource usage is averaged across runs; token usage is in millions (M).}
\label{tab:t9}
\scriptsize
\renewcommand{\arraystretch}{1.08}
\setlength{\tabcolsep}{6pt}
\begin{tabular}{@{}lcccc@{}}
\toprule
\textbf{Project} & \shortstack[c]{\textbf{Candidate paths}} & \shortstack[c]{\textbf{Input tokens (M)}} & \shortstack[c]{\textbf{Output tokens (M)}} & \textbf{Project runtime (s)}\\
\midrule
CicadasCMS & 132 & 0.31 & 0.07 & 1277.95 \\
JPress & 238 & 0.54 & 0.11 & 2250.21 \\
OFCMS & 205 & 0.47 & 0.10 & 1989.97 \\
PerfreeBlog & 312 & 0.71 & 0.15 & 2851.74 \\
JFinal CMS & 487 & 1.08 & 0.23 & 4329.37 \\
\midrule
\textbf{Total} & \textbf{1374} & \textbf{3.11} & \textbf{0.66} & \textbf{12,699.24} \\
\bottomrule
\end{tabular}
\end{table}

Larger candidate-path workloads are accompanied by higher token usage and longer runtimes across the five projects. 
CicadasCMS contains 132 candidates and completes testing in 1277.95 seconds, whereas JFinal CMS contains 487 candidates and completes in 4329.37 seconds.
The consistent ordering of path counts, token usage, and runtime indicates that candidate-path workload is a useful measure of project-level cost in this benchmark.

\subsubsection{Project Costs across Model Configurations}
\label{sec:pf-model-costs}

Table~\ref{tab:t10} compares mean confirmed-vulnerability counts, token usage, and project runtime for eight \PathConFuzz configurations on the five main projects, varying the constraint-inference model while fixing the static queries, shared mapping backend, and WFuzz execution procedure.

\begin{table}[!htbp]
\centering
\caption{Detection outcomes and project costs of PathConFuzz model configurations.}
\label{tab:t10}
\scriptsize
\begin{tabular}{@{}lccccc@{}}
\toprule
\textbf{Constraint model}
&\makecell[cc]{\textbf{Mean confirmed}\\\textbf{vulnerabilities}}
&\textbf{Input tokens (M)}
&\textbf{Output tokens (M)}
&\textbf{Total tokens (M)}
&\textbf{Project runtime (s)} \\
\midrule
qwen-7b & 31.8 & 3.11 & 1.03 & 4.14 & 24,235.69 \\
\textbf{qwen-7b(FL)} & \textbf{60.4} & \textbf{3.11} & \textbf{0.66} & \textbf{3.77} & \textbf{12,699.24} \\
CodeLlama-13B & 24.3 & 3.23 & 1.32 & 4.55 & 45,449.76 \\
CodeLlama-13B(FL) & 41.6 & 3.23 & 0.78 & 4.01 & 18,023.85 \\
gpt-5.6-terra & 53.2 & 3.32 & 1.06 & 4.38 & 36,374.84 \\
claude-opus-5 & 36.2 & 3.51 & 1.13 & 4.64 & 18,408.82 \\
gemini-3.8-flash & 41.2 & 3.42 & 4.36 & 7.78 & 10,830.13 \\
deepseek-v4.1-flash & 44.8 & 3.40 & 1.89 & 5.29 & 11,585.46 \\
\bottomrule
\end{tabular}
\end{table}

Across the eight configurations, \PathConFuzz with qwen-7b(FL) achieves the highest confirmed-vulnerability total (60.4) with the lowest token usage (3.77 M).
Fine-tuning also reduces the project runtime for both local model families: from 24,235.69 to 12,699.24 seconds for qwen-7b and from 45,449.76 to 18,023.85 seconds for CodeLlama-13B. 
The \PathConFuzz configurations using gemini-3.8-flash and deepseek-v4.1-flash complete the workload in 10,830.13 and 11,585.46 seconds, respectively, with confirmed-vulnerability totals of 41.2 and 44.8. 
The default configuration therefore combines the strongest detection performance with the lowest token consumption, whereas these two remote-model configurations have shorter project runtimes.

\subsubsection{Query-Generation Costs}
\label{sec:pf-query-costs}

Table~\ref{tab:t11} reports valid queries, token usage, and mean response time for the same 192 Source and CWE test tasks used in Table~\ref{tab:t5}.

\begin{table}[!htbp]
\centering
\caption{Valid queries, token usage, and mean response time for 192 RAG-assisted query-generation tasks. Token counts are cumulative over the query batch.}
\label{tab:t11}
\scriptsize
\renewcommand{\arraystretch}{1.08}
\setlength{\tabcolsep}{5pt}
\begin{tabular}{@{}lccccc@{}}
\toprule
\textbf{Query model} 
&\textbf{Valid queries} 
& \textbf{Input tokens} 
& \textbf{Output tokens} 
& \textbf{Total tokens} 
& \textbf{Mean response time (s)} \\
\midrule
qwen-7b & 69 & 1,101,312 & 498,624 & 1,599,936 & 16.72 \\
\textbf{qwen-7b(FL)} & \textbf{131} & \textbf{1,101,312} & \textbf{301,824} & \textbf{1,403,136} & \textbf{12.86} \\
CodeLlama-13B & 41 & 1,034,880 & 612,288 & 1,647,168 & 32.50 \\
CodeLlama-13B(FL) & 116 & 1,034,880 & 342,336 & 1,377,216 & 21.70 \\
gpt-5.6-terra & 109 & 949,595 & 408,061 & 1,357,656 & 40.89 \\
claude-opus-5 & 39 & 1,490,054 & 400,651 & 1,890,705 & 18.55 \\
gemini-3.8-flash & 89 & 1,333,904 & 2,412,687 & 3,746,591 & 80.09 \\
deepseek-v4.1-flash & 100 & 1,288,512 & 903,168 & 2,191,680 & 14.80 \\
\bottomrule
\end{tabular}
\end{table}

The qwen-7b(FL) configuration produces the most valid queries (131) and has the shortest mean response time (12.86 seconds) among the eight configurations. 
Relative to qwen-7b, fine-tuning increases the valid-query count from 69 to 131 while reducing output tokens from 498,624 to 301,824 and mean response time from 16.72 to 12.86 seconds.
The gpt-5.6-terra configuration uses the fewest total tokens (1,357,656) and produces 109 valid queries. 
These results show that task adaptation improves both query-generation quality and response efficiency in the qwen-7b configuration.

\noindent\textbf{Answer to RQ5.}
The default PathConFuzz configuration confirms the most vulnerabilities, has the shortest runtime among the methods in Table~\ref{tab:t8}, and uses fewer tokens than the coding agents. 
Across the five projects, larger candidate-path workloads are accompanied by greater token usage and longer project runtimes.
In the independent query evaluation, qwen-7b(FL) achieves the highest valid-query count and shortest mean response time.

\subsection{Discussion}

The experiments highlight two complementary contributions: task-specific recovery of path conditions and their reuse during fuzzing. 
Fine-tuning improves constraint extraction for both local model families, while the fixed-model comparison in Table~\ref{tab:t4} shows that structured constraint mapping improves detection relative to direct request generation.
The benefit therefore comes from both the quality of the recovered conditions and the way in which they guide subsequent testing.

The information ablations identify state requirements and cross-field relationships as particularly important. 
These conditions connect individual input values to the request context and operation sequence needed by the target path. 
Table~\ref{tab:t8} provides a related observation: PathConFuzz confirms more vulnerabilities than MioHint despite achieving lower branch coverage. 
Together, these results support directing test generation toward vulnerability-relevant input combinations and execution states.

The separation between constraint inference and request execution also supports reuse across testing engines. 
Applying the recovered conditions improves vulnerability discovery with both WFuzz and ZAP, while the default PathConFuzz configuration combines strong detection performance with low token usage and a short project runtime. 
This makes structured path constraints an effective interface between model-based analysis and practical vulnerability testing.

Finally, the reliability of dynamic verification depends on ensuring that the mapped oracle $O_p$ does not introduce false positives.
Rather than allowing the LLM to invent arbitrary evaluation logic, configuration checking restricts $O_p$ to deterministic, vulnerability-specific verification templates bound to the inferred observation step (e.g., DOM/HTML canary execution for XSS, baseline-differential or DBMS error confirmation for SQL injection, and known file markers for path traversal), and every candidate finding is replayed against a restored application state and manually verified with zero false positives across the reported vulnerabilities.

\subsection{Threats to Validity}
\label{sec:pf-threats}

This subsection discusses the factors that may affect the validity and generalizability of the reported results.

Constraint matching is affected by annotation granularity, semantic-equivalence rules, and the composition of the complexity categories. 
Independent annotation and adjudication reduce scoring bias. 
Static-query coverage and candidate-path assessment may exclude vulnerability-relevant paths before dynamic testing, while the configured verification conditions affect which runtime behaviors are confirmed. 
Project-level grouping of path samples and mechanism- and duplicate-aware grouping of query records restrict overlap under their respective criteria but cannot eliminate all semantic similarity or pretraining exposure.
The 192-task query comparison evaluates controlled Source and CWE tasks and does not by itself establish query-generation performance on arbitrary real-world repositories.

Entry-point adaptation, search strategies, and stopping conditions can influence method comparisons.
Coding-agent behavior may also depend on prompts, permissions, session state, and tool versions; findings are replayed against unmodified targets.
Common drivers may alter the invocation state and execution context, while differences between local inference and remote API services may affect runtime.
The conclusions apply to the evaluated subjects and execution conditions.
All tests are conducted in authorized environments, and vulnerability disclosure follows a coordinated process.

\section{Related Work}
\label{SEC:RelatedWork}

We review web fuzzing and static analysis, learning- and migration-based fuzzing, and LLM-assisted testing in relation to \PathConFuzz.

\subsection{Web Application Fuzzing and Static Analysis}
Fuzzing generates and mutates test inputs to expose vulnerability-related behavior~\cite{ref18,ref19,ref27}.
WFuzz~\cite{ref42} and ZAP~\cite{ref43} provide request-generation and testing capabilities, but their evaluated baseline configurations do not use the path-level constraints extracted by \PathConFuzz.
Specification-based approaches such as RESTler~\cite{ref62} and Morest~\cite{ref63} use interface information and execution feedback to construct stateful tests, while other approaches investigate parameters that available specifications do not expose~\cite{ref64}.
Static analysis identifies potential data-propagation paths, but static reachability alone does not establish exploitability~\cite{ref3,ref4}.
WDFuzz~\cite{ref70} also extracts program-derived parameter constraints and combines them with hierarchical scheduling.
The relevant comparison therefore concerns how constraints are represented and used rather than whether they are used at all.
\PathConFuzz retains variable bindings, required branch outcomes, transformation requirements, and supporting program statements in path-level records; the mapper converts these records into reusable generation and request-construction rules.
This separates the inferred conditions from the particular request instances executed by the testing engine.

\subsection{Learning-Based and Migration-Based Fuzzing}
Machine learning has been used to guide seed scheduling and input mutation~\cite{ref6,ref10,ref29}.
Transfer~\cite{ref44} guides client-program test generation toward program states captured from vulnerability-revealing library tests.
Vesta~\cite{ref45} incorporates exploit migration into search-based test generation to assess the exploitability of library vulnerabilities in client projects.
These approaches reuse an existing triggering test or exploit, whereas \PathConFuzz derives reusable input-generation constraints from candidate paths in the target application.
The distinction lies in the source and representation of testing guidance rather than in a general inability of migration-based methods to handle complex programs.

\subsection{LLM-Assisted Testing and Program Analysis}
LLMs have been used to generate tests and analyze the program conditions those tests must satisfy.
Fuzz4All~\cite{ref13} uses LLMs for input generation and mutation, while WhiteFox~\cite{ref14} analyzes compiler optimizations to derive requirements that guide test-program generation.
Generated outputs may contain unsupported program assumptions or fail to produce the intended behavior~\cite{ref15,ref35,ref39}.
Magneto~\cite{ref46} decomposes the process of triggering library vulnerabilities along a call chain into stepwise directed-fuzzing tasks and uses LLMs to assist with seed generation.
\PathConFuzz instead uses structured path-level constraints as the interface between model inference and reusable fuzzing configurations.
Model outputs guide candidate selection and test generation, while vulnerability findings require runtime evidence satisfying the configured verification conditions.

\section{Conclusions and Future Work}
\label{SEC:ConclusionsFutureWork}

In this paper, we presented \PathConFuzz, a constraint-guided fuzzing framework for Java web applications. 
The framework combines targeted path discovery, path-level semantic analysis, and constraint-guided testing to produce vulnerability findings supported by code locations and runtime evidence. 
The default constraint-inference model, qwen-7b(FL), achieves a constraint-extraction F1 of 87.59\%, and \PathConFuzz with this model confirms 20 of the 21 reference vulnerabilities in the extended benchmark.
Across the five main projects, the sum of its per-project mean confirmed-vulnerability counts is 60.4, and it completes testing faster than the evaluated independent methods and coding agents.
In practical validation, \PathConFuzz discovers 17 previously unknown vulnerabilities, 16 of which have been assigned CVE identifiers.

These results support the use of structured path constraints as reusable guidance for vulnerability testing.
Incomplete path discovery, inaccurate constraint inference, and limited runtime-verification scope remain challenges; future work will improve constraint recovery on Complex paths and broaden the range of applications evaluated.

\begin{acks}
This work was funded by the Frontier Technologies R\&D Program of Jiangsu under Grant No. BF2025012.
\end{acks}

\bibliographystyle{ACM-Reference-Format}
\bibliography{base}

\end{document}